\PassOptionsToPackage{unicode}{hyperref}
\PassOptionsToPackage{hyphens}{url}
\documentclass[
  11pt,
  a4paper,
]{article}
\usepackage{xcolor}
\usepackage[margin=22mm]{geometry}
\usepackage{amsmath,amssymb}
\usepackage{iftex}
\ifPDFTeX
  \usepackage[T1]{fontenc}
  \usepackage[utf8]{inputenc}
  \usepackage{textcomp} % provide euro and other symbols
\else % if luatex or xetex
  \usepackage{unicode-math} % this also loads fontspec
  \defaultfontfeatures{Scale=MatchLowercase}
  \defaultfontfeatures[\rmfamily]{Ligatures=TeX,Scale=1}
\fi
\usepackage{lmodern}
\ifPDFTeX\else
\fi
\IfFileExists{upquote.sty}{\usepackage{upquote}}{}
\IfFileExists{microtype.sty}{% use microtype if available
  \usepackage[]{microtype}
  \UseMicrotypeSet[protrusion]{basicmath} % disable protrusion for tt fonts
}{}
\usepackage{setspace}
\makeatletter
\@ifundefined{KOMAClassName}{% if non-KOMA class
  \IfFileExists{parskip.sty}{%
    \usepackage{parskip}
  }{% else
    \setlength{\parindent}{0pt}
    \setlength{\parskip}{6pt plus 2pt minus 1pt}}
}{% if KOMA class
  \KOMAoptions{parskip=half}}
\makeatother
\usepackage{longtable,booktabs,array}
\usepackage{calc} % for calculating minipage widths
\usepackage{etoolbox}
\makeatletter
\patchcmd\longtable{\par}{\if@noskipsec\mbox{}\fi\par}{}{}
\makeatother
\IfFileExists{footnotehyper.sty}{\usepackage{footnotehyper}}{\usepackage{footnote}}
\makesavenoteenv{longtable}
\NewDocumentCommand\citeproctext{}{}

\makeatletter
 \let\@cite@ofmt\@firstofone
 \def\@biblabel#1{}
 \def\@cite#1#2{{#1\if@tempswa , #2\fi}}
\makeatother
\newlength{\cslhangindent}
\newlength{\csllabelwidth}
\newenvironment{CSLReferences}[2] % #1 hanging-indent, #2 entry-spacing
 {\begin{list}{}{%
  \setlength{\itemindent}{0pt}
  \setlength{\leftmargin}{0pt}
  \setlength{\parsep}{0pt}
  \ifodd #1
   \setlength{\leftmargin}{\cslhangindent}
   \setlength{\itemindent}{-1\cslhangindent}
  \fi
  \setlength{\itemsep}{#2\baselineskip}}}
 {\end{list}}
\usepackage{calc}

\providecommand{\tightlist}{%
  \setlength{\itemsep}{0pt}\setlength{\parskip}{0pt}}
\usepackage{graphicx}
\usepackage{needspace}
\usepackage{sectsty}
\allsectionsfont{\raggedright}
\usepackage{newunicodechar}
\usepackage{seqsplit}
\microtypesetup{protrusion=false}
\newunicodechar{−}{\ensuremath{-}}
\newunicodechar{±}{\ensuremath{\pm}}
\newunicodechar{≈}{\ensuremath{\approx}}
\newunicodechar{×}{\ensuremath{\times}}
\newunicodechar{≥}{\ensuremath{\geq}}
\newunicodechar{≤}{\ensuremath{\leq}}
\newunicodechar{→}{\ensuremath{\rightarrow}}
\newunicodechar{Σ}{\ensuremath{\Sigma}}
\newunicodechar{φ}{\ensuremath{\phi}}
\newunicodechar{π}{\ensuremath{\pi}}
\newunicodechar{√}{\ensuremath{\surd}}
\newunicodechar{·}{\ensuremath{\cdot}}
\newunicodechar{ŷ}{\ensuremath{\hat{y}}}
\newunicodechar{ȳ}{\ensuremath{\bar{y}}}
\newunicodechar{²}{\textsuperscript{2}}
\newunicodechar{³}{\textsuperscript{3}}
\newunicodechar{¹}{\textsuperscript{1}}
\newunicodechar{⁷}{\textsuperscript{7}}
\newunicodechar{⁸}{\textsuperscript{8}}
\newunicodechar{⁹}{\textsuperscript{9}}
\newunicodechar{⁻}{\textsuperscript{\ensuremath{-}}}
\newunicodechar{ⁿ}{\textsuperscript{n}}
\usepackage{bookmark}
\IfFileExists{xurl.sty}{\usepackage{xurl}}{} % add URL line breaks if available
\hypersetup{
  hidelinks,
  pdfcreator={LaTeX via pandoc}}

\author{}
\date{}

\begin{document}

\setstretch{1.1}
\Needspace{8\baselineskip}

\section{Illusory-motion signals emerge in a connectome-constrained
model of the fly visual system trained on optic
flow}\label{illusory-motion-signals-emerge-in-a-connectome-constrained-model-of-the-fly-visual-system-trained-on-optic-flow}

\textbf{Eiji Watanabe}

Laboratory of Neurophysiology, National Institute for Basic Biology,
Okazaki, Japan

eijwat@gmail.com · ORCID 0000-0001-9089-8122

\Needspace{8\baselineskip}

\subsection{Abstract}\label{abstract}

Stationary patterns with repeating asymmetric luminance steps appear to
move, and both humans and flies respond to them. We asked whether such
responses arise in FlyVis, a recurrent network whose wiring follows the
fly visual connectome and which is trained only to estimate optic flow
from naturalistic video. We presented static motion illusion-like
discrete design (MIDD) disks, previously used in human psychophysics,
and read out the decoded flow. At initialization the direction-dependent
rotational component was absent (\(|A|<3\times10^{-9}\)); it appeared
during ordinary optic-flow training, although no MIDD was in the
training set. Its direction depended on the luminance of the
intermediate sector: negative for a dark gray (43 of 50 pretrained
networks) and positive for a light gray (40 of 50), and the same signs
appeared in 14 networks trained from scratch (12/14 and 13/14). As in
human observers, the response to four-level patterns followed from the
difference between responses to their three-level components (mean
held-out \(R^2=0.90\)), and this rule held within each network even
though the component responses differed between networks. The response
was about three orders of magnitude smaller than that to physical
rotation, varied with stimulus phase, was not restricted to MIDD
patterns, and depended on the learned pairing of network and decoder. A
circuit model built from the fly connectome and a generic motion task
thus acquires a structured response to static patterns that shares the
luminance-dependent reversal and the summation rule described for human
illusory motion.

\Needspace{8\baselineskip}

\subsection{Introduction}\label{introduction}

Some stationary images appear to move. In the Fraser--Wilcox family of
illusions, of which Kitaoka's ``Rotating Snakes'' is the best-known
example, a repeating sequence of luminance steps produces a steady drift
in a direction set by the order of the steps (Kitaoka and Ashida 2003;
Conway et al. 2005; Backus and Oruç 2005). Because nothing in the image
moves, these patterns expose how motion signals are computed from
spatial structure.

Two earlier studies frame the present work. First, a deep network
trained only to predict the next frame of natural videos (PredNet)
produced rotational motion for Rotating Snakes images that it had never
seen, in the direction that humans perceive (Watanabe et al. 2018).
Illusory motion can therefore arise as a by-product of learning about
real motion; later work found that this output varies between trained
instances of the same architecture (Kirubeswaran and Storrs 2023).
Second, human psychophysics with motion illusion-like discrete design
(MIDD) disks, which reduce the illusion to three or four luminance
levels repeated around a ring, established two regularities (Kobayashi
and Watanabe 2023). The perceived direction of a three-level pattern
reverses as the intermediate luminance goes from dark to light, and the
perceived velocity of a four-level pattern is predicted by the
difference between the velocities of its two three-level components. The
amount of illusion and the luminance at which the direction reversed
differed between observers, whereas the summation rule held for all of
them.

The fly offers a way to ask where such signals come from at the level of
an identified circuit. Flies turn in response to static illusion
patterns much as humans perceive them to move, and this behavior depends
on the direction-selective T4 and T5 neurons (Agrochao et al. 2020). The
pathway from photoreceptors to T4/T5 is mapped cell type by cell type
and synapse by synapse (Maisak et al. 2013; Strother et al. 2017), flies
and humans share motion-estimation strategies (Clark et al. 2014), and
ON/OFF asymmetries in this pathway are tuned to the statistics of
natural scenes (Fitzgerald et al. 2011; Leonhardt et al. 2016).

FlyVis turns this anatomy into a trainable model (Lappalainen et al.
2024). Its recurrent network has the cell types and connectivity of the
fly optic lobe, and its free parameters are fitted end-to-end so that a
decoder can estimate optic flow from rendered Sintel movies. No neural
recordings are used in training, yet the ensemble median predicted the
measured ON/OFF preference of all 32 cell types for which it is known,
and the networks recovered ON-motion selectivity in T4, OFF-motion
selectivity in T5, and the absence of direction selectivity in nine of
their input cell types; some predictions failed, including a reversed
Tm4 response (Lappalainen et al. 2024). In the animal, T4/T5 signals are
pooled by wide-field lobula-plate tangential cells (Borst and Egelhaaf
1989); in FlyVis this stage is replaced by a learned two-layer
convolutional decoder that maps instantaneous network activity to a flow
field. Because the decoder sees only the current activity, the
comparison across time that motion estimation requires is carried out in
the recurrent network. Fifty independently trained networks share the
same wiring, so differences among them reflect the learned parameters
alone.

Here we present the MIDD disks of the human study to FlyVis and measure
the decoded flow. We ask three questions. Does a network constrained by
the fly connectome and trained only on optic flow acquire a response to
static illusion patterns? Does that response show the two regularities
found in humans, the luminance-dependent reversal and the summation
rule? And what makes its sign and size differ between networks that
share one wiring diagram? Decoded flow is the output of a model; we use
it to study the computation, and we do not treat it as a measurement of
what a fly or a person perceives.

\Needspace{8\baselineskip}

\subsection{Results}\label{results}

\Needspace{4\baselineskip}

\subsubsection{Measuring the response to a static
pattern}\label{measuring-the-response-to-a-static-pattern}

A three-level MIDD (3MIDD) repeats the sectors black, intermediate gray
of luminance \(C\), and white 24 times around a ring; a four-level MIDD
(4MIDD) repeats black, \(C_1\), white, \(C_2\) (Fig. 1A). Each pattern
has a Mirror version in which the order of the sectors is reversed. We
showed each disk as a stationary 1-s movie to the 50 pretrained FlyVis
networks and averaged the decoded flow over the last 0.8 s.

The decoded flow for a static disk was dominated by a spatial pattern
that was the same for the Original and Mirror versions and therefore
carries no information about the order of the sectors. We removed it by
taking half the difference between the two fields. What remains is the
component that reverses when the pattern is mirrored, and it was
rotational (Fig. 1C). We summarize it by the scalar \(A=(T_O-T_M)/2\),
where \(T\) is the mean tangential (clockwise-positive) component of the
flow over the ring, and summarize the shared part by \(S=(T_O+T_M)/2\).
\(A\) is our measure of the illusory-motion signal.

Two reference points give the scale. A physically rotating propeller was
decoded with the correct sign in 50 of 50 networks (Fig. 1B;
Supplementary Fig. S1), with a mean tangential flow of about 9 for
clockwise rotation. For the static 3MIDD with \(C=48\), mean \(|A|\) was
0.0105, about one thousandth of the response to real rotation and a
median of 3.4\% of the mean flow magnitude evoked by the static disk
itself. The signal is small, as the percept is in humans, but its sign
is systematic, as shown next.

\clearpage

\Needspace{4\baselineskip}

\subsubsection{Figure 1. Decoded flow for physical rotation and for
static MIDD
patterns}\label{figure-1.-decoded-flow-for-physical-rotation-and-for-static-midd-patterns}

\begin{center}
\includegraphics[width=0.95\textwidth,height=0.76\textheight,keepaspectratio]{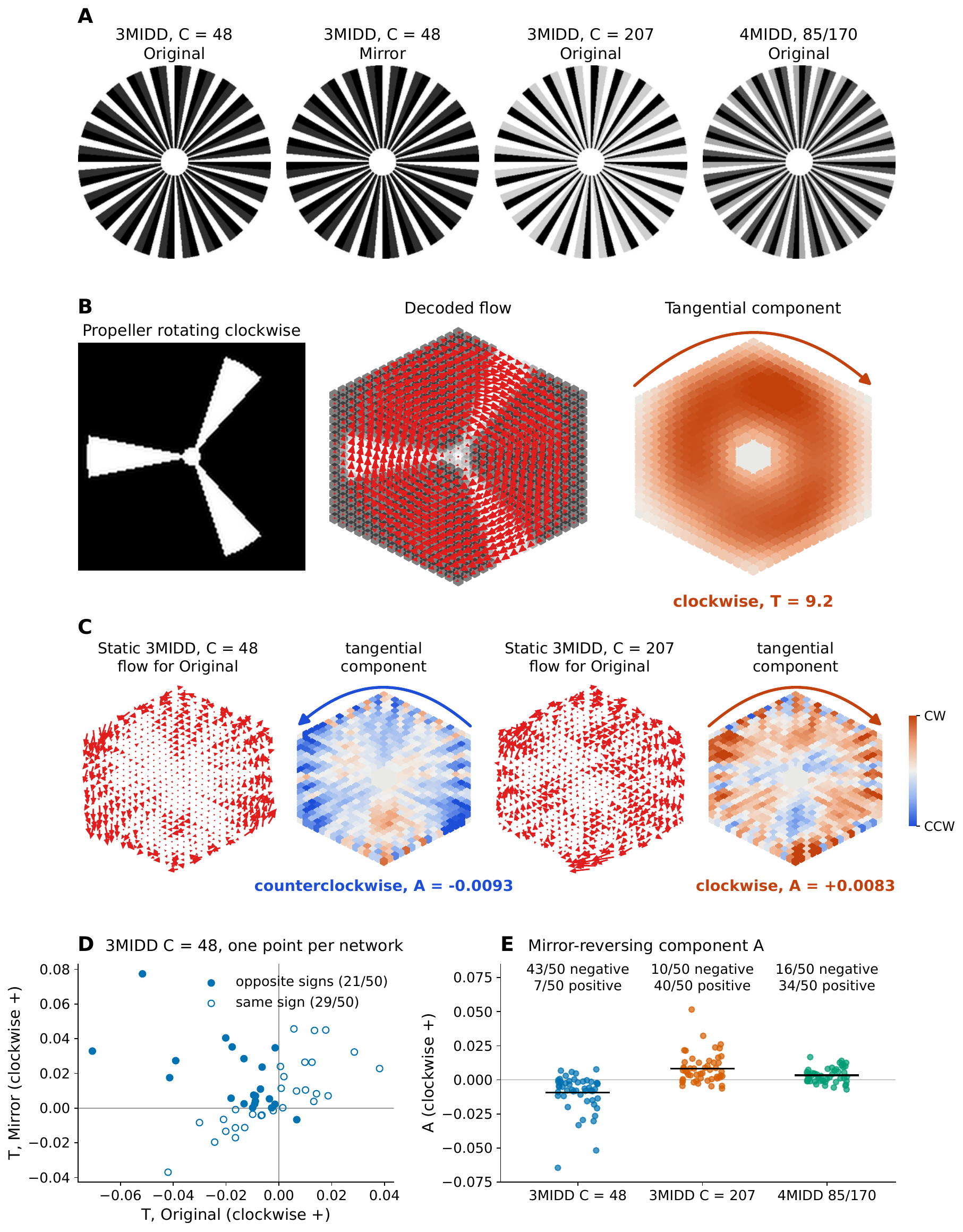}
\end{center}

\textbf{A}, MIDD stimuli. A three-level MIDD (3MIDD) repeats black, an
intermediate gray of luminance C, and white 24 times, clockwise in the
Original; the Mirror reverses the order. A four-level MIDD (4MIDD)
repeats black, C1, white, C2. \textbf{B}, A propeller rotating clockwise
(left), the decoded flow (middle; arrows, drawn on the luminance sampled
by the 721 receptors), and its tangential component at each receptor
(right). \textbf{C}, Static 3MIDD with C = 48 and C = 207: half the
difference between the flows decoded for Original and Mirror, which is
the part of the flow for Original that reverses in Mirror, and its
tangential component. The mean tangential component over the ring is A.
Curved arrows give the net direction. B and C show the mean of the 50
pretrained networks over frames 10--49; arrow lengths and colour ranges
are scaled within each panel. \textbf{D}, Mean tangential flow T for
Original against Mirror, 3MIDD C = 48; filled symbols, networks in which
the two have opposite signs. \textbf{E}, A for the three reference
patterns; one point per network, bars show means. All panels use the
native single-eye rendering and clockwise-positive flow.

\clearpage

\Needspace{4\baselineskip}

\subsubsection{The response emerges during optic-flow
training}\label{the-response-emerges-during-optic-flow-training}

If the response were a property of the wiring alone it would be present
before training. We trained 14 networks from scratch and evaluated every
saved checkpoint (Fig. 2A--C). At initialization, \(|A|\) was below
\(3\times10^{-9}\) for every network and every stimulus (Fig. 2E). It
rose as the Sintel endpoint error fell, and by 100,000 steps the median
\(|A|\), normalized by the mean flow magnitude, was 0.038 for \(C=48\),
0.035 for \(C=207\), and 0.024 for the 4MIDD with \(C_1=85\) and
\(C_2=170\). No MIDD or other illusion pattern was part of the training
data. The response is therefore learned, and it is learned from a task
that contains only real motion, as in the video-prediction network of
Watanabe et al. (2018), here with a different architecture and a
different objective.

The sign of the learned response was reproducible. At 100,000 steps
\(A\) was negative in 12 of 14 networks for \(C=48\) and positive in 13
of 14 for \(C=207\) (two-sided binomial \(p=0.013\) and \(0.0018\);
Bonferroni-adjusted \(p=0.039\) and \(0.0055\)), and these majorities
held at every checkpoint from 90,000 to 100,000 steps (Fig. 2C--D). For
the 4MIDD, 11 of 14 networks were positive (\(p=0.057\), adjusted
\(0.17\)). Responses to other static images grew over the same period
(Supplementary Fig. S8), a point we return to below.

\clearpage

\Needspace{4\baselineskip}

\subsubsection{Figure 2. The response to static patterns emerges during
optic-flow
training}\label{figure-2.-the-response-to-static-patterns-emerges-during-optic-flow-training}

\begin{center}
\includegraphics[width=0.95\textwidth,height=0.76\textheight,keepaspectratio]{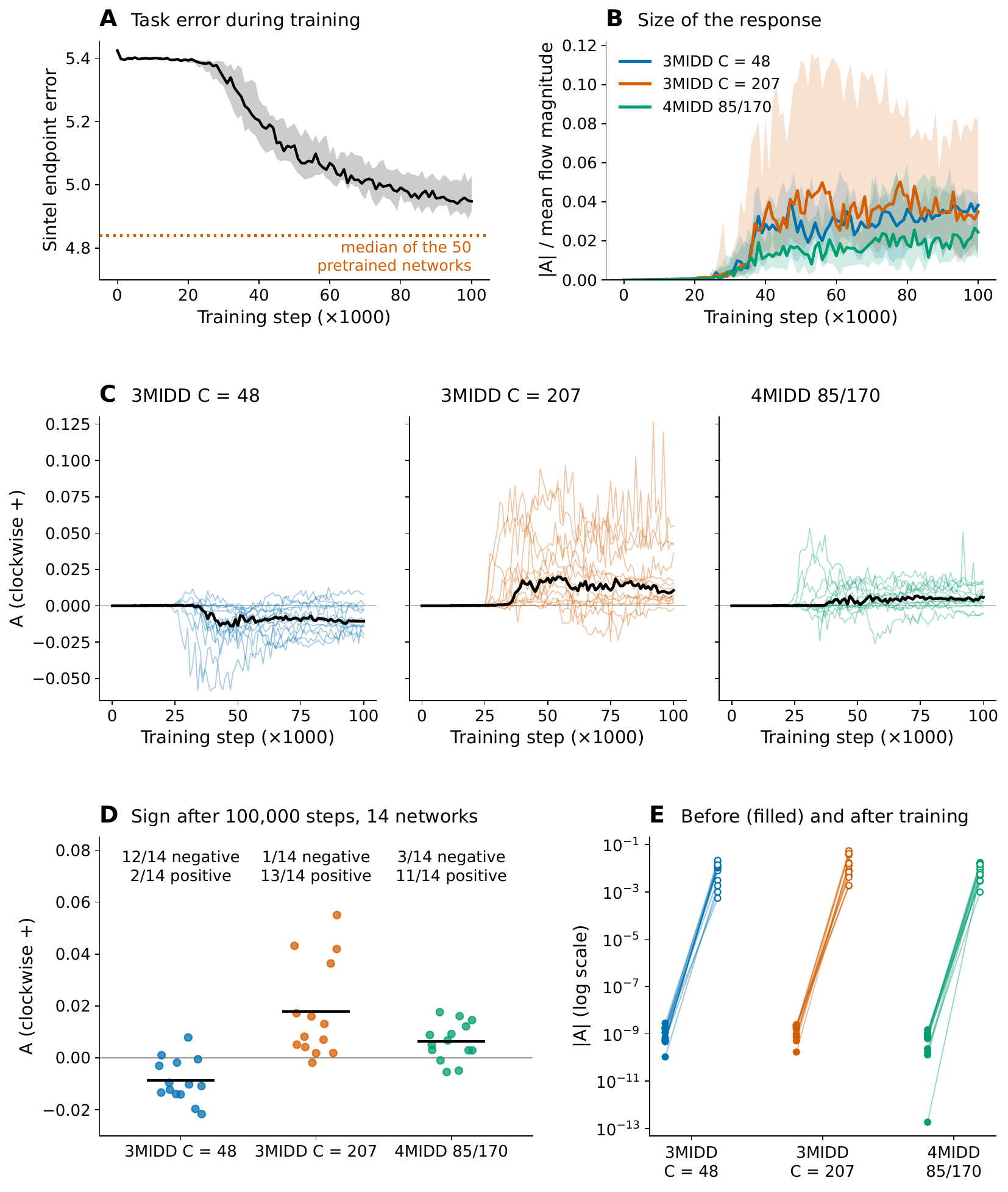}
\end{center}

Fourteen networks trained from scratch, evaluated at every 1,000 steps
up to 100,000; native single-eye rendering, clockwise-positive flow.
\textbf{A}, Sintel endpoint error (median and interquartile range across
networks). \textbf{B}, \textbar A\textbar{} divided by the mean flow
magnitude evoked by the same disks (median and interquartile range).
\textbf{C}, A during training for the three reference patterns; thin
lines, individual networks; black, median. \textbf{D}, A at 100,000
steps; one point per network, bars show means. \textbf{E},
\textbar A\textbar{} at initialization (filled) and at 100,000 steps
(open), on a logarithmic scale; lines connect the same network.

\clearpage

\Needspace{4\baselineskip}

\subsubsection{The direction depends on the intermediate
luminance}\label{the-direction-depends-on-the-intermediate-luminance}

In the 50 pretrained networks we varied the intermediate luminance of
the 3MIDD over 15 levels (Fig. 3A--B). The mean response was negative
for \(C=16\)--112 and positive for \(C=128\)--239: the decoded rotation
reversed as the intermediate sector went from dark to light. At
\(C=48\), \(A\) was negative in 43 of 50 networks (mean −0.0093), and at
\(C=207\) it was positive in 40 of 50 (mean +0.0083; Fig. 1E).
Thirty-four networks showed both signs in this order and one showed the
opposite order (Fig. 3C). Within networks, \(A\) increased with \(C\)
(median Spearman \(\rho=0.69\); positive in 44 of 50). In 31 networks
\(A\) crossed zero exactly once, at a luminance that differed from
network to network (mean \(C=130\), s.d. 44).

Human observers show the same form of dependence: the perceived rotation
of a three-level MIDD is strongly correlated with the intermediate
luminance and reverses at a luminance that differs between observers
(Kobayashi and Watanabe 2023). The polarity differs. For a dark
intermediate sector the human percept runs from black through gray to
white, whereas the decoded flow runs from white through gray to black,
and conversely for a light sector.

\clearpage

\Needspace{4\baselineskip}

\subsubsection{Figure 3. Dependence on the intermediate luminance, and
static
controls}\label{figure-3.-dependence-on-the-intermediate-luminance-and-static-controls}

\begin{center}
\includegraphics[width=0.95\textwidth,height=0.76\textheight,keepaspectratio]{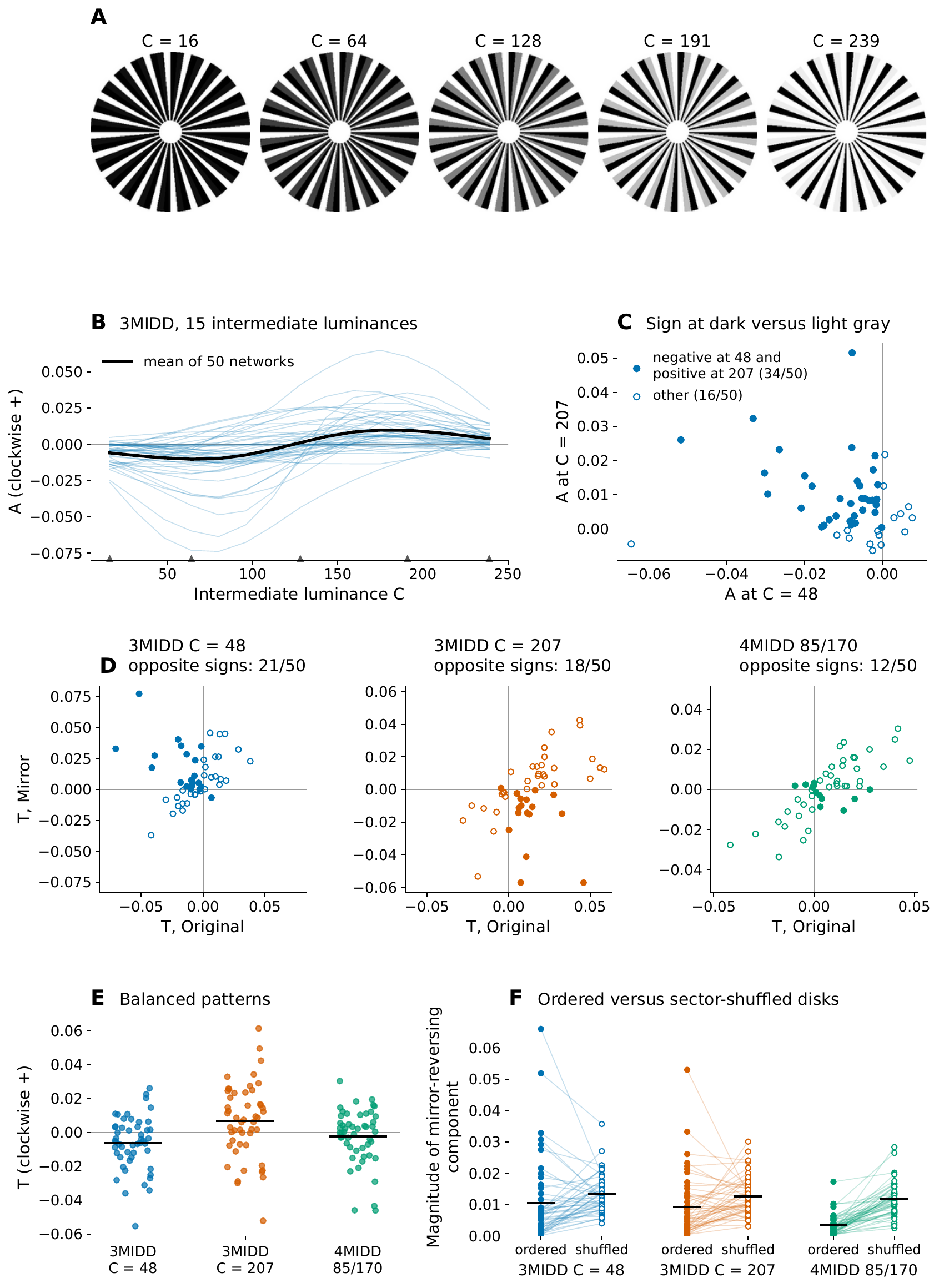}
\end{center}

Fifty pretrained networks, native single-eye rendering,
clockwise-positive flow. \textbf{A}, 3MIDD Originals at five of the 15
intermediate luminances tested (triangles in B). \textbf{B}, A against
the intermediate luminance C; thin lines, individual networks.
\textbf{C}, A at C = 207 against A at C = 48; filled symbols, networks
with a negative value at C = 48 and a positive value at C = 207.
\textbf{D}, T for Original against Mirror for the three reference
patterns; filled symbols, opposite signs. \textbf{E}, T for balanced
patterns, in which every luminance transition occurs equally often in
both directions. \textbf{F}, Magnitude of the mirror-reversing component
for ordered disks and for disks with shuffled sectors (mean of ten
shuffles per network); lines connect the same network, bars show means.

\clearpage

\Needspace{4\baselineskip}

\subsubsection{Four-level responses follow from three-level
responses}\label{four-level-responses-follow-from-three-level-responses}

In humans, the perceived velocity of a four-level MIDD is predicted by
the difference between the velocities of the two three-level MIDDs that
it combines (Kobayashi and Watanabe 2023). We tested the same rule on
the decoded flow,

\[
A_4(C_1,C_2)\approx \alpha\,[A_3(C_1)-A_3(C_2)]+\beta ,
\]

in ten networks, for all 21 pairs of seven luminances, using a rendering
in which the disk covers eight adjoining visual fields (Fig. 4A--C). The
three-level difference accounted for most of the variance in the
four-level response (mean \(R^2=0.93\) across networks), and its sign
matched the observed sign in 96.5\% of pairs. The mean slope was 0.83,
with a small offset of 0.0074 in magnitude, so the relation is close to,
but not exactly, a plain difference. When all pairs containing one
luminance were held out, the rule fitted on the remaining pairs
predicted them with mean \(R^2=0.90\) (95\% CI 0.86--0.94; Fig. 4D;
Supplementary Fig. S7).

The rule was shared, but its inputs were not. Each network's four-level
responses were predicted well by its own three-level responses, and much
less well by the mean three-level curve of the other nine networks (mean
held-out \(R^2=0.54\)), by another single network's curve (0.34), or by
the luminance difference \(C_1-C_2\) alone (0.18; all three comparisons
Holm-adjusted \(p=0.006\); Fig. 4E). This mirrors the human data, in
which the size of the illusion and the reversal point were individual
while the summation rule was common.

The rule concerns the scalar \(A\) and was strong in the eight-field
rendering. In a seven-field comparison it remained strong at higher
sampling resolution (mean \(R^2=0.93\)) and was weaker at the native
resolution of a single eye model (0.44; Supplementary Fig. S2), which
indicates that how finely the ring is sampled by the receptor lattice
matters for composition.

A classical account of this illusion family is that a compressive
nonlinearity applied to local motion-detector outputs before spatial
pooling leaves a residual that does not cancel in an asymmetric pattern
(Bach and Atala-Gérard 2020). An array of Reichardt detectors behaved
accordingly: with linear pooling its output for static MIDD was near
zero, and with the saturating nonlinearity it was directional, with the
same net tangential direction as FlyVis for the two reference patterns
and the same ordering of magnitudes (3MIDD larger than 4MIDD;
Supplementary Fig. S4). Over a 21 × 21 grid of 4MIDD luminances, the
mirror-reversing parts of the array output and of one FlyVis network
were correlated (\(r=0.46\)) and agreed in sign at 81\% of the 326 grid
points at which both were reliably different from zero. A simple
nonlinear detector array thus reproduces part of the structure of the
FlyVis response, and the remainder shows that the trained network is not
reducible to it.

\clearpage

\Needspace{4\baselineskip}

\subsubsection{Figure 4. Four-level responses follow from three-level
responses}\label{figure-4.-four-level-responses-follow-from-three-level-responses}

\begin{center}
\includegraphics[width=0.95\textwidth,height=0.76\textheight,keepaspectratio]{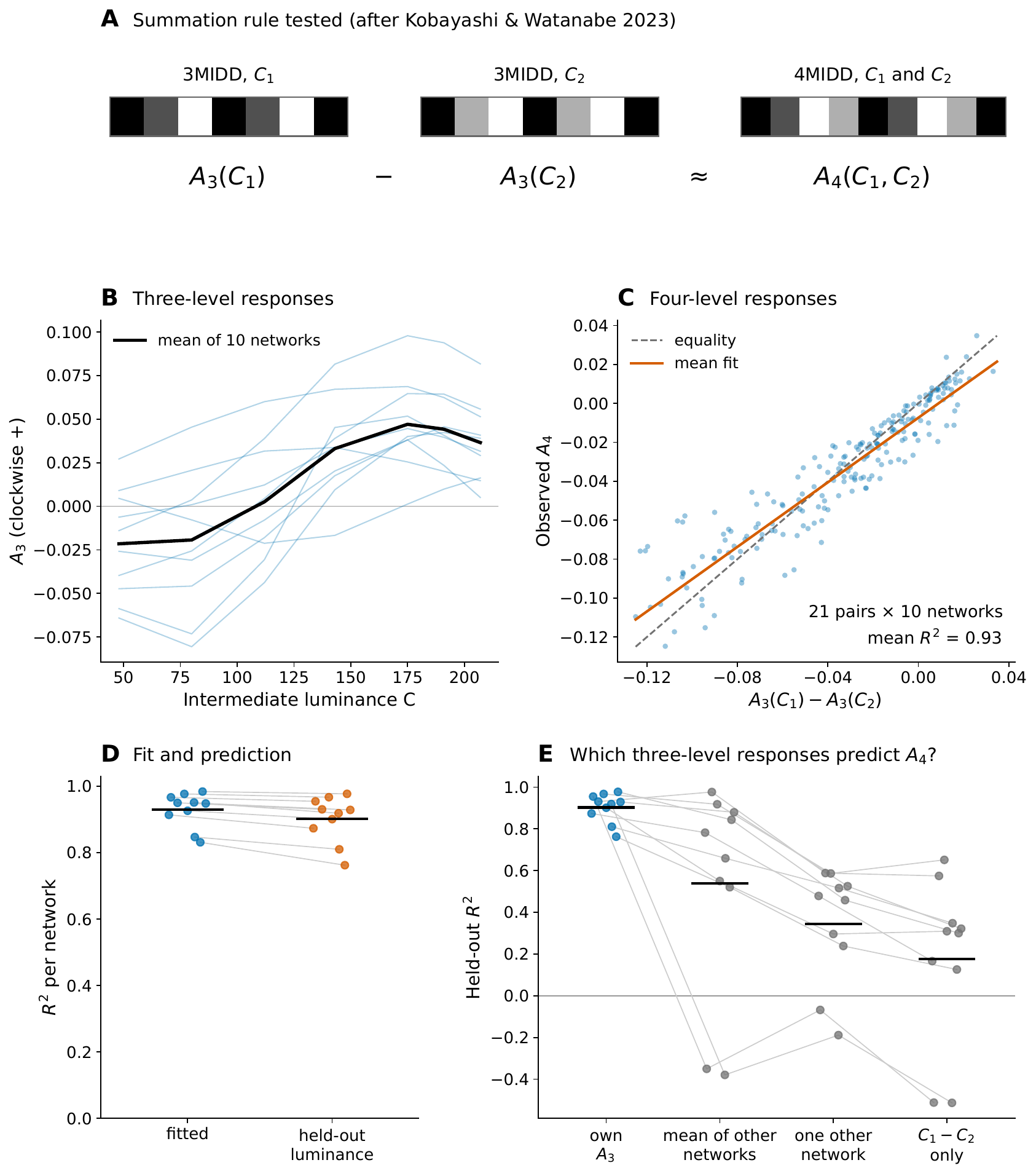}
\end{center}

Ten pretrained networks (000--009), eight-field rendering, seven
intermediate luminances and their 21 pairs. Values are shown
clockwise-positive; the stored eight-field scalars, which are
counterclockwise-positive, were negated. \textbf{A}, The rule tested:
the response to a four-level pattern is compared with the difference
between the responses to the two three-level patterns that it combines.
\textbf{B}, Three-level response against intermediate luminance; thin
lines, individual networks. \textbf{C}, Observed four-level response
against the three-level difference for all pairs and networks, with the
line of equality and the mean of the per-network linear fits.
\textbf{D}, R² of the fit in each network, and R² for pairs containing a
held-out luminance. \textbf{E}, Held-out R² when the three-level
responses are those of the same network, the mean of the other nine
networks, a single other network (mean over the nine), or are replaced
by the luminance difference. Lines connect the same network; bars show
means.

\clearpage

\Needspace{4\baselineskip}

\subsubsection{Sign and magnitude vary with phase and across
networks}\label{sign-and-magnitude-vary-with-phase-and-across-networks}

Rotating the disk by a fraction of one sector period changes which
receptors fall on which sectors. Across twelve such phases for \(C=48\),
networks kept their relative ordering (absolute-agreement ICC(A,1) =
0.76; Fig. 5A--B), and the value at the reference phase tracked the
phase average (\(r=0.88\); same sign in 39 of 50 networks). The
magnitude nevertheless depended on phase: the phase-averaged mean was
−0.0038 compared with −0.0093 at the reference phase, 34 networks
changed sign at one or more phases, and the phase-averaged \(A\) was
negative in 32 of 50. Small shifts of the disk and restriction to the
outer receptors, where the sectors are sampled most finely, changed
\(A\) and \(S\) as well (Fig. 5C--E; Supplementary Figs. S5, S6). The
coarse hexagonal lattice of the model eye, about 31 receptors across a
disk of 72 sectors, is thus a major source of variation, and values at
the reference phase (Figs. 1--3) should be read with this in mind.

Whether the Original and Mirror disks give flows of opposite sign
depends on both components: the raw signs differ exactly when
\(|A|>|S|\). This was the case in 21 of 50 networks at \(C=48\), 18 of
50 at \(C=207\), and 12 of 50 for the 4MIDD (Fig. 1D; Fig. 3D). In the
remaining networks the shared component was the larger one, and the
direction-dependent signal rode on top of it.

Differences between networks were not explained by how well they solved
the training task. Sintel endpoint error was weakly related to signed
\(A\) (\(\rho=0.28\)), to \(|A|\) (\(\rho=-0.22\)), and to phase
variability (\(\rho=-0.33\)); none of the three associations remained
below 0.05 after Holm correction (adjusted \(p=0.09\), \(0.13\) and
\(0.06\)). A link to the learned circuit solution is suggested by T4c
tuning, which Lappalainen et al. (2024) showed to fall into distinct
clusters across networks. Phase-averaged \(A\) at \(C=48\) was −0.0077
in the 31 networks with upward-selective T4c, as in the fly, and +0.0027
and +0.0026 in the 7 downward-selective and 12 untuned networks
(permutation \(p=0.018\), Holm-adjusted \(p=0.053\); Fig. 5F;
Supplementary Table S5A).

\clearpage

\Needspace{4\baselineskip}

\subsubsection{Figure 5. Dependence on phase, sampling, and the learned
circuit
solution}\label{figure-5.-dependence-on-phase-sampling-and-the-learned-circuit-solution}

\begin{center}
\includegraphics[width=0.95\textwidth,height=0.76\textheight,keepaspectratio]{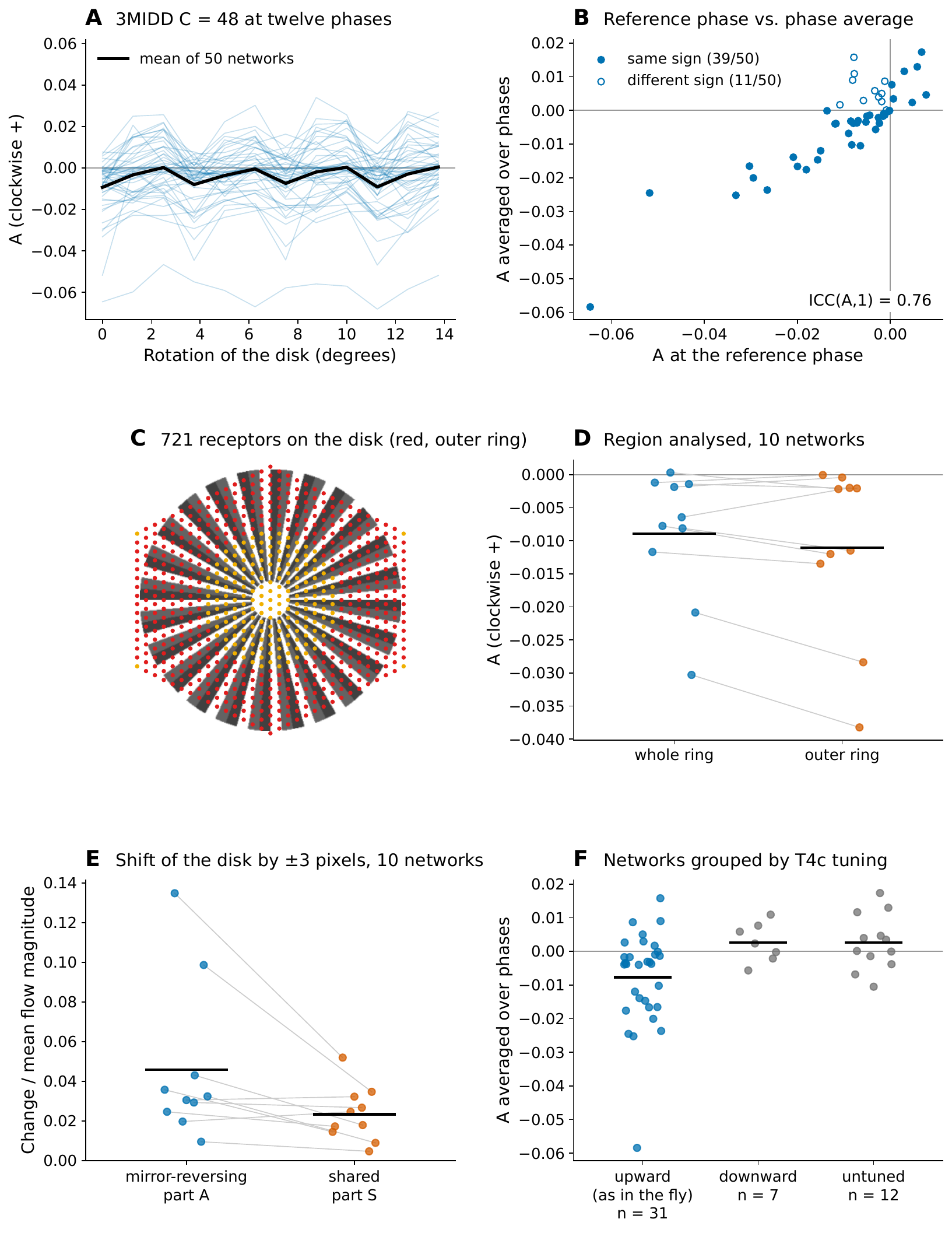}
\end{center}

3MIDD C = 48, clockwise-positive flow. \textbf{A}, A at twelve rotations
of the disk spanning one 15° period of the pattern, 50 pretrained
networks. \textbf{B}, A at the reference phase against A averaged over
the twelve phases; filled symbols, same sign. \textbf{C}, The 721
receptors of the model eye drawn on the disk; red, the outer ring in
which one pattern period spans at least two receptor spacings.
\textbf{D}, A computed over the whole analysis ring and over the outer
ring (ten networks). \textbf{E}, Change in A and in S when the disk is
shifted by 3 pixels, relative to the mean flow magnitude (ten networks,
mean over shifts). \textbf{F}, Phase-averaged A in the 50 pretrained
networks grouped by the tuning of their T4c cells (clusters of
Lappalainen et al.~2024). Lines connect the same network; bars show
means.

\clearpage

\Needspace{4\baselineskip}

\subsubsection{Static structure in general evokes decoded
motion}\label{static-structure-in-general-evokes-decoded-motion}

The response was not confined to the MIDD arrangement. When the sectors
of each disk were shuffled while preserving its luminance histogram, the
mirror-dependent component was as large as or larger than for the
ordered disk (mean magnitude, ordered versus shuffled: 0.0106 versus
0.0133 at \(C=48\), 0.0094 versus 0.0126 at \(C=207\), and 0.0034 versus
0.0117 for the 4MIDD; Fig. 3F; Supplementary Fig. S5). Balanced disks,
in which each transition occurs equally often in both directions (Fig.
3E), random-pixel images, and uniform gray fields also gave nonzero
tangential flow. The responses to shuffled, balanced, and uniform images
developed during training along with the MIDD response (Supplementary
Fig. S8). Varying the number of sectors showed that the standard 72 and
96 sectors were not the optimum in any of ten networks; the response
changed with spatial frequency and sampling (Supplementary Fig. S6).

Optic-flow training therefore makes the network and its decoder
responsive to static spatial structure of many kinds. What distinguishes
the ordered MIDD is not the size of its response but its regularity: a
sign that follows the intermediate luminance across independently
trained networks, and a four-level response that can be computed from
three-level ones.

\Needspace{4\baselineskip}

\subsubsection{The response depends on motion pathways and on the
learned
readout}\label{the-response-depends-on-motion-pathways-and-on-the-learned-readout}

To ask which signals the decoded response relies on, we replaced the
activity of selected cell types at the decoder input with their activity
for a uniform gray field, leaving the recurrent network untouched (Fig.
6A--C; Supplementary Fig. S9). In ten networks, replacing T4, or T4 and
T5 together, shifted the \(C=48\) response by +0.054 (95\% CI
0.014--0.100) and +0.067 (0.031--0.110) of the mean flow magnitude. The
same replacement changed the decoded response to a rotating propeller
and to moving edges. The static-pattern response thus passes through the
same T4/T5 channels as real motion, in line with the dependence of the
fly's behavioral response on these neurons (Agrochao et al. 2020).

Finally, we paired each of ten networks with the decoder of every other
(Fig. 6A, D--E; Supplementary Fig. S10). Matched pairs decoded both
directions of a drifting grating correctly in 10 of 10 cases; mismatched
pairs did so in 9 of 90, and their static response was larger (mean
\(|A|\) 0.028 versus 0.009 for matched pairs). Each decoder is thus
adapted to its own network, and the decoded response to a static pattern
is a property of the trained pair.

\clearpage

\Needspace{4\baselineskip}

\subsubsection{Figure 6. The response depends on motion pathways and on
the learned
readout}\label{figure-6.-the-response-depends-on-motion-pathways-and-on-the-learned-readout}

\begin{center}
\includegraphics[width=0.95\textwidth,height=0.76\textheight,keepaspectratio]{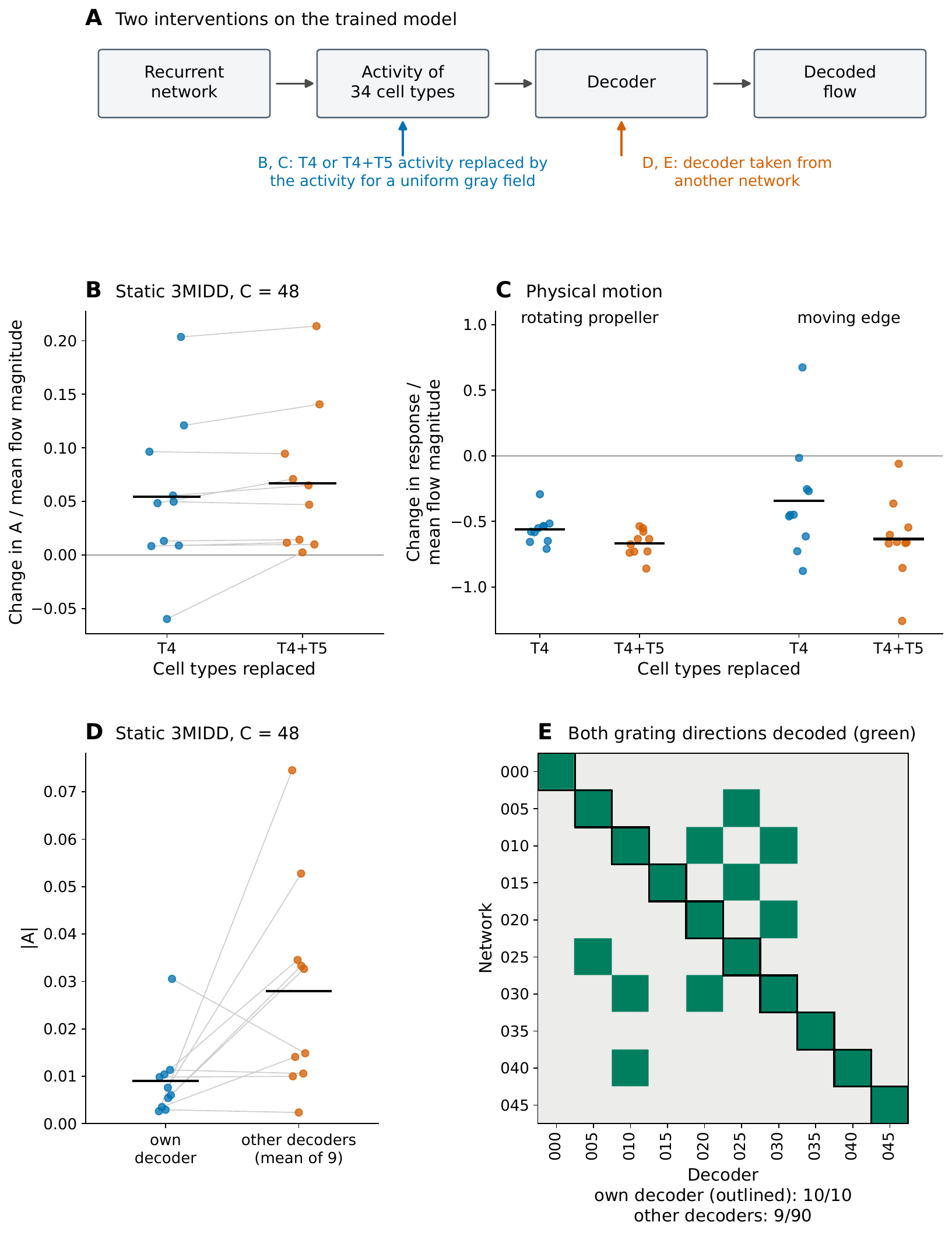}
\end{center}

\textbf{A}, The two interventions. \textbf{B}, Change in A for static
3MIDD C = 48 when the activity of T4, or of T4 and T5, at the decoder
input is replaced by their activity for a uniform gray field, divided by
the mean flow magnitude without replacement (ten networks, 000--009).
\textbf{C}, The same measure for the clockwise-minus-counterclockwise
response to a rotating propeller and the rightward-minus-leftward
response to a moving edge. \textbf{D}, \textbar A\textbar{} for static
3MIDD C = 48 when each of ten networks (000, 005, \ldots, 045) is read
out by its own decoder or by the decoders of the other nine (mean).
\textbf{E}, Network--decoder pairs that decode both directions of a
drifting grating with the correct sign. Lines connect the same network;
bars show means.

\clearpage

\Needspace{8\baselineskip}

\subsection{Discussion}\label{discussion}

A network with the wiring of the fly visual system, trained only to
estimate optic flow in rendered movies, acquired a direction-dependent
response to static illusion patterns. The response was absent at
initialization, appeared during training without any illusion pattern in
the training data, took a sign set by the intermediate luminance in most
independently trained networks, and combined across luminance levels by
a difference rule. These are the properties that characterize the human
percept of the same patterns (Kobayashi and Watanabe 2023), apart from
polarity.

\Needspace{4\baselineskip}

\subsubsection{Illusory motion as a by-product of learning to see
motion}\label{illusory-motion-as-a-by-product-of-learning-to-see-motion}

Watanabe et al. (2018) found that a network trained to predict video
frames reproduced illusory rotation and proposed that the illusion
follows from learning the regularities of real motion. The present
result extends this observation along two dimensions. The objective is
different, supervised flow estimation in place of frame prediction, and
the architecture is a connectome with identified cell types in place of
a generic convolutional hierarchy. That a static-pattern response
appears in both cases suggests that it is a common consequence of
fitting motion-sensitive circuitry to natural image sequences. The
nonlinear detector array points to one way in which this can happen
(Bach and Atala-Gérard 2020): a system tuned to natural scenes need not
be linear, and a nonlinearity ahead of spatial pooling turns an
asymmetric static pattern into a net directional signal. ON/OFF
asymmetries of the kind that improve velocity estimation in natural
scenes are a candidate source of such nonlinearity in the fly pathway
(Fitzgerald et al. 2011; Leonhardt et al. 2016).

\Needspace{4\baselineskip}

\subsubsection{A shared rule with individual
parameters}\label{a-shared-rule-with-individual-parameters}

The human data separated two levels: local motion signals whose strength
and reversal point differ between observers, and an integration stage
that sums them in the same way in everyone (Kobayashi and Watanabe
2023). The model shows the same separation. The three-level response
curve was specific to each network, to the extent that another network's
curve was a poor predictor, whereas the difference rule held in every
network tested. In FlyVis the fifty networks share one connectome, so
the individual part must come from the learned parameters. Fixing the
wiring and the task does not fix the solution, as Lappalainen et al.
(2024) showed for the tuning of T4c and as has been described for
machine-learning models in general (D'Amour et al. 2022). The tendency
of networks with fly-like T4c tuning to share one sign of the response
suggests that this variation is structured by the circuit solution a
network has found, a relationship that could be tested directly with the
cell-type response properties of the fifty networks.

\Needspace{4\baselineskip}

\subsubsection{What the fly model adds}\label{what-the-fly-model-adds}

Because every unit in FlyVis corresponds to a cell type, the response
can be related to circuit elements. It depended on T4 and T5 activity at
the decoder input, the neurons that carry the fly's behavioral response
to static illusions (Agrochao et al. 2020). It also depended on the
readout: decoders were not interchangeable between networks. In the fly,
the corresponding readout is performed by lobula-plate tangential cells
with fixed, wide receptive fields (Borst and Egelhaaf 1989), and
replacing the learned decoder with a tangential-cell-like pooling of
T4/T5 activity would be a natural next step toward a comparison with
behavior.

\Needspace{4\baselineskip}

\subsubsection{Limitations}\label{limitations}

Decoded flow is a model output and we did not compare it quantitatively
with fly behavior or with new human measurements; the comparison with
human data concerns the form of the dependence on luminance and the
summation rule. The response is small relative to that for physical
motion, it is sensitive to the phase and placement of the disk on the
coarse receptor lattice, and its polarity is opposite to the human
percept. It is not specific to MIDD: other static images, including
shuffled ones, evoke responses of similar or greater magnitude. The
summation rule was established for the scalar \(A\) in an eight-field
rendering and was weaker at the native resolution of a single eye model.
We did not train networks without the connectome constraint, so we
cannot say which properties depend on it. The interventions replace
activity at the decoder input in a model and are not equivalent to
silencing neurons in an animal, and the detector array is a partial
computational analogy.

\Needspace{8\baselineskip}

\subsection{Methods}\label{methods}

\Needspace{4\baselineskip}

\subsubsection{Model and networks}\label{model-and-networks}

We used the connectome-constrained recurrent networks of FlyVis and
their optic-flow decoders (Lappalainen et al. 2024), with FlyVis v1.2.0
(commit \texttt{\seqsplit{92b3845cc426dd309a1a0e1b3890156c42e14021}}).
The pretrained networks were obtained with
\texttt{\seqsplit{flyvis\ download-pretrained}}.

Three sets of networks were used. (i) The 50 pretrained networks of the
FlyVis ensemble (\texttt{\seqsplit{flow/0000/000}}--\texttt{049}) were
used for Figs. 1, 3 and 5A--B, for the static controls, for the
comparison with task error, and for the propeller calibration. Subsets
of ten of them were used where stated: networks 000--009 for the
summation rule (Fig. 4), for phase analyses of the other two reference
patterns, for placement, radial and sector-count analyses, and for
decoder-input replacement (Fig. 6B--C); networks 000, 005, \ldots, 045
for the exchange of decoders (Fig. 6D--E). (ii) Fourteen networks were
trained from scratch for this study (seeds 000--013; Fig. 2). (iii)
Silencing inside the recurrent network used six of the networks trained
from scratch at step 250,000 (seeds 001, 002, 003 and 010, with 002 as a
hold-out, and seeds 000 and 008 for comparison). Identical numbers in
different sets do not denote the same network. The sets and the
conditions of each analysis are listed in Table S1.

\Needspace{4\baselineskip}

\subsubsection{Stimuli}\label{stimuli}

A 3MIDD has 72 sectors of equal angle: the Original repeats the
luminances {[}0, C, 255{]} 24 times in the clockwise direction and the
Mirror repeats {[}255, C, 0{]}. A balanced 3MIDD repeats {[}0, C, 0,
255, C, 255{]} 12 times. A 4MIDD has 96 sectors: the Original repeats
{[}0, C1, 255, C2{]} 24 times, the Mirror repeats {[}0, C2, 255, C1{]},
and the balanced pattern repeats {[}0, C1, 255, C2, 0, C2, 255, C1{]} 12
times. Mirror therefore denotes a reversal of the spatial order of the
luminances, not an inversion of contrast. In the balanced patterns every
luminance transition occurs equally often in both directions; they are
analysed as stimuli in their own right. Patterns are generated by
\texttt{\seqsplit{src/flyvis\_midd/stimuli.py}}.

Images are 382 × 382 pixels, with an inner and outer ring diameter of 55
and 382 pixels as in the human study (Kobayashi and Watanabe 2023),
white outside the ring, at phase 0° unless stated. Integer luminances
are divided by 255. The three reference patterns are 3MIDD with C = 48
and C = 207 and 4MIDD with C1 = 85 and C2 = 170. The luminance series
(Fig. 3) uses C = 16, 32, 48, 64, 80, 96, 112, 128, 143, 159, 175, 191,
207, 223 and 239.

The propeller (Fig. 1B; Supplementary Fig. S1) has three blades and is
shown stationary, rotating clockwise, or rotating counterclockwise at 1
Hz, as 128 × 128-pixel images.

\Needspace{4\baselineskip}

\subsubsection{Rendering and
presentation}\label{rendering-and-presentation}

In the single-eye rendering, the image is sampled by the FlyVis eye
model \texttt{\seqsplit{BoxEye(extent=15,\ kernel\_size=13)}}: 721
receptors on a hexagonal lattice, each averaging a 13 × 13-pixel patch
with zero padding. All analyses use this rendering unless stated.

The summation rule (Fig. 4) uses an eight-field rendering, in which the
image is centred on a black 3:2 canvas spanning eight adjoining fields
arranged in rows of 3, 2 and 3 with row offsets {[}0, 1, 0{]}; the
canvas is resized bilinearly (\texttt{\seqsplit{align\_corners=False}})
to fit the layout. Decoded vectors at coincident positions are averaged
within each frame after rounding coordinates to eight decimals. The
comparison of renderings (Supplementary Fig. S2) uses a seven-field
layout at the native resolution and at a higher resolution
(\texttt{\seqsplit{highres\_232}}); results are reported separately for
each rendering.

Every stimulus is a movie of 50 frames at 50 Hz (dt = 0.02 s); a static
stimulus repeats one image. Before each movie the network state is
brought to steady state for 1 s on the first frame
(\texttt{\seqsplit{network.fade\_in\_state}}), and these frames are not
recorded. Networks and decoders are in evaluation mode without
gradients, on CPU in single precision
(\texttt{\seqsplit{run\_flow\_inference}} in
\texttt{\seqsplit{src/flyvis\_midd/flow.py}}). The decoder returns a
flow vector (u, v) at each receptor and frame. All measures use frames
10--49. The flow fields in Fig. 1B--C are the decoder output averaged
over these frames and over the 50 pretrained networks; for the static
patterns the half-difference between the Original and Mirror fields is
shown, and the mean tangential component of that field over the analysis
ring equals A.

\Needspace{4\baselineskip}

\subsubsection{Tangential flow and the components A and
S}\label{tangential-flow-and-the-components-a-and-s}

Receptor positions are in image coordinates, with x rightward and y
downward, and the decoder vector is converted once as (u, v) → (u, −v).
For a receptor displaced by (dx, dy) from the mean receptor position, at
radius r, the clockwise unit tangent is (−dy/r, dx/r). The analysis ring
comprises receptors with 0.14 r\_max ≤ r ≤ 0.98 r\_max (698 receptors).
T is the mean, over these receptors and frames 10--49, of the projection
of the flow on the tangent; positive T is clockwise. G is the mean
Euclidean magnitude of the flow over the same receptors and frames. Both
are in the units of the decoder output
(\texttt{\seqsplit{image\_rotation\_flow\_metrics}} in
\texttt{\seqsplit{src/flyvis\_midd/rotation.py}}).

For each network, pattern and condition, A = (T\_O − T\_M)/2 and S =
(T\_O + T\_M)/2, where T\_O and T\_M are the values for Original and
Mirror. T\_O and T\_M have opposite signs exactly when
\textbar A\textbar{} \textgreater{} \textbar S\textbar. The balanced
pattern does not enter these definitions. Where A is expressed relative
to flow magnitude, it is divided by the mean of G for Original and
Mirror.

In the eight-field rendering, T is computed with the tangent (dy/r,
−dx/r) over the ring 0.14--0.98 of the image radius centred on the
placed image, so that the stored scalars are counterclockwise-positive;
a rotating propeller rendered in the same way gave negative values for
clockwise and positive values for counterclockwise rotation in all ten
networks (Supplementary Fig. S1E). In Fig. 4 these scalars are negated
so that all figures are clockwise-positive.

For the propeller, the direction is counted as correct when T/G is
positive for clockwise and negative for counterclockwise rotation.
Rotation is counted as detected when, in addition, the smaller
\textbar T/G\textbar{} of the two directions exceeds 0.1 and the smaller
ratio of G for the moving propeller to G for the stationary propeller
exceeds 3.

\Needspace{4\baselineskip}

\subsubsection{Static controls}\label{static-controls}

Sector-shuffled disks were made by permuting the luminances among the
sectors, which preserves the histogram of the sectors and of the image;
ten shuffles were drawn for each pattern (seed 2026100301). For ordered
and shuffled disks alike, the mirror-reversing component was computed
from the image and its left--right reflection, and the ten shuffles were
averaged within each network. Differences between ordered and shuffled
disks are summarized across networks with 10,000 bootstrap resamples of
networks (seed 2026100504). Further controls were images of random
pixels with the luminance histogram of the pattern, a uniform gray field
of luminance 128, and the propeller at 382 × 382 pixels. For a uniform
field only T and G are defined.

\Needspace{4\baselineskip}

\subsubsection{Summation rule}\label{summation-rule}

For each of the ten networks, A3(C) was measured for seven luminances
(48, 80, 112, 143, 175, 191 and 207) and A4(C1, C2) for the 21 pairs
with C1 \textless{} C2. Within each network, A4 was regressed on A3(C1)
− A3(C2) by ordinary least squares with an intercept, and
\(R^2=1-\Sigma(y-\hat y)^2/\Sigma(y-\bar y)^2\). Sign agreement compares
the sign of A3(C1) − A3(C2), without fitting, with the sign of A4, for
pairs in which \textbar A3(C1) − A3(C2)\textbar{} is at least 5\% of the
range of A3 in that network (18--21 pairs per network). All summaries
are computed within networks and then averaged across networks.

For held-out prediction, all pairs containing one luminance were
removed, slope and intercept were fitted on the remaining pairs, and the
removed pairs were predicted; the measured A3 at the held-out luminance
was used to form the prediction. Each pair is predicted in two folds,
giving 42 predictions per network. Leaving out single pairs gave similar
results (Table S6).

The same procedure was applied with other predictors in place of the
network's own A3 difference: the mean A3 curve of the nine other
networks, the A3 curve of each of the nine other networks individually
(averaged within the target network before comparison), and C1 − C2.
Differences in mean held-out \(R^2\) were assessed with 10,000 bootstrap
resamples of networks and an exact paired sign-flip test over the
\(2^{10}\) sign assignments, with Holm adjustment across the three
comparisons (seed 2026100502). As further references (Supplementary Fig.
S7F), the A3 values were replaced by random smooth antisymmetric
functions B(C1) − B(C2), with B drawn from a Gaussian process with a
squared-exponential kernel (length scale 0.25, and 0.1 and 0.5 as
alternatives), centred and scaled to the root-mean-square of A3 in each
network; 2,000 draws were used (seed 2026100305), with rank-based p
values and Holm adjustment.

\Needspace{4\baselineskip}

\subsubsection{Phase, placement, sampling, and sector
count}\label{phase-placement-sampling-and-sector-count}

The phase analysis rotated the 3MIDD with C = 48 to twelve equally
spaced phases covering one 15° period of the pattern (steps of 1.25°) in
all 50 pretrained networks; the other two reference patterns were tested
in networks 000--009. ICC(A,1) is the single-measure, absolute-agreement
intraclass correlation computed on the network × phase matrix of A, with
intervals from 10,000 bootstrap resamples of networks.

Placement was tested by shifting the disk by 3 pixels in either
direction along the horizontal or the vertical image axis, with white
fill and no interpolation, keeping the analysis ring fixed (networks
000--009). The change in A and in S relative to the unshifted disk was
divided by G.

For the radial analysis, the spacing between each receptor and its
nearest neighbour was computed from the receptor positions, and the arc
length of one pattern period at radius r is 2πr/24. A, S and G were
recomputed from the stored flow in seven radial bins and in the outer
ring, defined as the receptors at which one period spans at least two
receptor spacings (532 of the 698 receptors).

The number of sectors was varied over 36, 48, 60, 72, 84, 96 and 120 for
3MIDD and 32, 48, 64, 72, 80, 96 and 120 for 4MIDD, at two phases (0 and
half of one unit), in ten networks (008, 009 and 005, fixed first, then
000--004, 006 and 007). The image size, ring and luminances were
unchanged, so that the density of edges varies with the number of
sectors.

\Needspace{4\baselineskip}

\subsubsection{Networks trained from
scratch}\label{networks-trained-from-scratch}

Checkpoints were saved every 1,000 steps. The archive contains 2,586
files: 2,567 regular checkpoints, including step 0, and 19 irregular
ones that were not used. All fourteen networks have checkpoints up to
step 100,000, and the analyses in the main text use steps 0--100,000. A,
S and G were computed at every checkpoint. The step at which the
response appears (Supplementary Fig. S8A--B) was evaluated for
thresholds of \textbar A\textbar{} of 0.0005, 0.001, 0.002 and 0.005, as
the first checkpoint above threshold and as the first of three
consecutive checkpoints above threshold; networks that do not cross are
counted as such and medians refer to those that cross. Sign counts at
step 100,000 were compared with a probability of 0.5 by exact two-sided
binomial tests, with Bonferroni adjustment across the three patterns.

Sintel endpoint error was evaluated at each checkpoint on a fixed set of
15 samples (sequences 0, 5, 10, 15 and 22, three vertical splits each),
without augmentation, with 19 frames resampled to 40 frames at dt = 0.02
s and a central crop of 0.7. These sequences were not held out from
training, so the value tracks progress on the task and is not a test
error.

Static controls during training (Supplementary Fig. S8E--F) were
evaluated at steps 0, 10,000, 50,000 and 100,000 for 3MIDD C = 48, its
balanced pattern, one shuffled disk, and the uniform field. Responses to
the propeller and to moving edges (Supplementary Fig. S8G--H) were
evaluated every 10,000 steps in three networks (seeds 000, 004 and 007)
chosen before the evaluation.

\Needspace{4\baselineskip}

\subsubsection{Task error of the pretrained
networks}\label{task-error-of-the-pretrained-networks}

Endpoint error of the 50 pretrained networks was evaluated on the same
15 Sintel samples, after 0.5 s of steady-state preparation, as the mean
endpoint error over 40 frames and 721 receptors. Its Spearman
correlations with A at the reference phase, with \textbar A\textbar, and
with the standard deviation of A across phases divided by G were
computed with 10,000 bootstrap resamples of networks and Holm adjustment
across the three.

\Needspace{4\baselineskip}

\subsubsection{Replacement of activity at the decoder
input}\label{replacement-of-activity-at-the-decoder-input}

The decoder receives the activity of 34 cell types. In the main analysis
(Fig. 6B--C; networks 000--009), the activity of selected cell types was
replaced by their activity for a uniform gray field of luminance 0.5,
matched in frame and receptor position; the recurrent network was not
simulated again. The cell types replaced were T4a, T4b, all T4, all T4
and T5, Tm1 (as a control), and all inputs. We verified that replacing
nothing reproduces the original output exactly and that channels not
selected are unchanged. Stimuli were 3MIDD Original and Mirror at seven
luminances (0, 48, 85, 128, 170, 207 and 255), the stationary and
rotating propeller, and edges moving right and left. The measure is the
change in the paired contrast (Original minus Mirror for MIDD at C = 48,
clockwise minus counterclockwise for the propeller, right minus left for
edges, each halved) caused by the replacement, divided by G without
replacement. Intervals are from 10,000 bootstrap resamples of networks
(seed 2026100502).

A second analysis (Supplementary Fig. S9C) replaced the activity by its
mean over the 21 3MIDD conditions of the summation experiment (seven
luminances × Original, Mirror and balanced), in the two renderings of
Supplementary Fig. S2. With x and y the vectors of A3 over the seven
luminances without and with replacement, the gain is (y·x)/(x·x) and the
loss of the response is 1 − gain. Mean losses are given with intervals
from 50,000 bootstrap resamples of networks (seed 10012) and one-sided
exact sign-flip tests; T4a was specified as the primary test, and
Benjamini--Hochberg adjustment was applied within the other families of
tests. The two analyses differ in baseline and stimuli and are not
pooled.

The relation between activity and decoded flow (Supplementary Fig. S9B,
G) was examined for the same 34 cell types in ten networks. The
preferred direction of each cell type was obtained from responses to
edges of intensity 0 and 1 moving in 12 directions (30° steps), leaving
out the network under study. The activity measure is the
Original-minus-Mirror half-difference of activity, weighted by the
tangential component of the preferred direction and averaged over the
ring and frames; it is normalized by its root-mean-square over the seven
luminances and is retained when that value exceeds the largest
corresponding value for the balanced patterns. Spearman correlations
with A3 across the seven luminances were computed within networks, with
Benjamini--Hochberg adjustment.

\Needspace{4\baselineskip}

\subsubsection{Silencing within the recurrent
network}\label{silencing-within-the-recurrent-network}

In the six networks of set (iii), the activity of all T4c or all T4d
cells was set to zero throughout the steady-state preparation and the
stimulus (Supplementary Fig. S9D, H). As a reference, the same number of
T4 cells was silenced at random positions, matched to the target within
twelve angular sectors (199 random sets per network and target). The
effect on A was averaged over twelve phases of 3MIDD C = 48. The effect
on the task is the change in Sintel endpoint error on sequences 12, 13
and 16; sequences 2, 7 and 9, which had been used for calibration, were
excluded.

\Needspace{4\baselineskip}

\subsubsection{Exchange of decoders}\label{exchange-of-decoders}

Each of ten networks (000, 005, \ldots, 045) was read out by each of the
ten decoders, for 3MIDD C = 48 and for a horizontal grating of three
spatial cycles drifting at one temporal cycle per second, contrast 0.35,
rightward or leftward. The grating response is Q = (ū\_right −
ū\_left)/2, and both directions are counted as correct when the mean u
is positive for rightward and negative for leftward drift. For
comparisons between a network's own decoder and the others, the nine
other decoders were averaged within each network. The variation of A and
of Q over the 10 × 10 table was divided into the parts attributable to
network, to decoder and to their interaction by a two-way decomposition
of the centred sum of squares (Supplementary Fig. S10C--D). Intervals
are percentiles of 10,000 bootstrap resamples (seed 2026100312) in which
the ten model identities were drawn with replacement and the same draw
was applied to networks and decoders; because each pair is measured
once, interaction and measurement error cannot be separated.

\Needspace{4\baselineskip}

\subsubsection{Prolonged presentation}\label{prolonged-presentation}

Three pretrained networks (024, 041 and 042), chosen as the 90th, 50th
and 10th percentiles of \textbar A\textbar{} for 3MIDD C = 48, were
shown the static disk for 500 frames (10 s) without resetting the state
(Supplementary Fig. S3). The steady-state preparation lasted 0, 0.5, 1
or 2 s. In a further condition the image was displaced from frame to
frame by up to 1 or 2 pixels along a fixed random path (seed 2026100414)
that starts and ends at zero displacement. Windows of frames 10--49,
50--99, 200--249 and 450--499 were defined in advance.

\Needspace{4\baselineskip}

\subsubsection{Detector array}\label{detector-array}

The detector array (Supplementary Fig. S4) follows Bach and Atala-Gérard
(2020): local motion-detector outputs d are passed through the
saturating function \(f(d)=\sqrt{2}\,d/\sqrt{1+d^2}\) before spatial
summation; without this function the summed output for static patterns
is zero to numerical precision. The sign of the array output and of the
FlyVis output (network 000, single-eye rendering) was fixed with
physically rotating stimuli before static patterns were compared. For
the 4MIDD luminance grid, C1 and C2 were varied in 21 steps each; the
mirror-reversing and shared parts of each output were obtained by
exchanging C1 and C2. Sign agreement was computed over the 326 grid
points classed as robust in the stored analysis, and the correlation
over all 441 points. These grid values describe one network and are not
independent samples.

\Needspace{4\baselineskip}

\subsubsection{T4c tuning}\label{t4c-tuning}

The assignment of the 50 pretrained networks to three clusters of T4c
tuning (upward-selective, 31 networks; downward-selective, 7; untuned,
12) was taken from the clustering distributed with FlyVis (Lappalainen
et al. 2024). Phase-averaged A for 3MIDD C = 48 was compared across
clusters by a permutation F test (20,000 permutations), with Holm
adjustment across three endpoints (Table S5A).

\Needspace{4\baselineskip}

\subsubsection{Statistics and
reproducibility}\label{statistics-and-reproducibility}

The unit of analysis is the network. Luminances, pairs, phases,
positions and checkpoints are repeated measurements within networks and
are summarized within each network before any comparison across
networks. Figures show individual networks with means, or medians with
interquartile ranges, as stated in the legends.

All figures are drawn from stored responses and summaries by
\texttt{\seqsplit{scripts/render\_figures\_v2.py}}; no model inference
is needed to reproduce them.

\Needspace{8\baselineskip}

\subsection{Data and code
availability}\label{data-and-code-availability}

Code, processed data, figure scripts and the manuscript source are
available at https://github.com/eijwat/flyvis-midd-we, a public fork of
the project's master repository, which is kept private (see
Acknowledgements). The repository is archived at Zenodo
(https://doi.org/10.5281/zenodo.24433182; this DOI resolves to the
latest archived version). All figures can be redrawn from the stored
data without running the model
(\texttt{\seqsplit{scripts/render\_figures\_v2.py}}; Table S4). FlyVis
v1.2.0 (commit
\texttt{\seqsplit{92b3845cc426dd309a1a0e1b3890156c42e14021}}) and the
pretrained networks are distributed by the FlyVis project
(\texttt{\seqsplit{flyvis\ download-pretrained}}). Checkpoints of the
networks trained from scratch are in
\texttt{\seqsplit{data/checkpoints/learning\_custom\_checkpoints.zip}}.

Supplementary Tables S1--S6 follow the supplementary figures. The flow
fields of Fig. 1B--C are stored in
\texttt{\seqsplit{data/precomputed/fig01/fig1\_flow\_fields.npz}}; they
were recomputed with
\texttt{\seqsplit{scripts/generate\_fig1\_flow\_fields.py}}, and the
tangential flow recomputed from them agrees with the stored
network-level table to within \(3\times10^{-7}\). Records for the
analyses of T4c tuning, T4/T5 activity and ON/OFF currents are in
\texttt{\seqsplit{data/precomputed/supplementary/biological\_constraints/}}.

\Needspace{8\baselineskip}

\subsection{Acknowledgements}\label{acknowledgements}

The research project reported here was carried out by two people, E.W.
and a collaborator. Because the collaborator strongly wishes to remain
anonymous, the collaborator's master repository on GitHub is kept
private, and E.W. has made a fork of it public. This manuscript was
submitted by E.W. after consultation with the collaborator. E.W. takes
full responsibility for its content, and expresses the deepest respect
for the collaborator.

This work was supported by the Ministry of Education, Culture, Sports,
Science and Technology (MEXT), Japan, through SPReAD (Supporting
Pioneering Research through AI for 1,000 Discovery challenges).

The analysis code, the analyses and drafts of this manuscript were
prepared with the help of AI assistants (OpenAI GPT, Google Gemini and
Anthropic Claude, including Claude Code) under the direction of the two
researchers. The author is responsible for the content.

\Needspace{8\baselineskip}

\subsection{Supplementary text}\label{supplementary-text}

\Needspace{4\baselineskip}

\subsubsection{Relation to circuit properties of the
networks}\label{relation-to-circuit-properties-of-the-networks}

\textbf{T4c tuning.} Phase-averaged A for 3MIDD C = 48 was compared
across the three clusters of T4c tuning in the 50 pretrained networks.
Mean A was −0.007707 in upward-selective networks (n = 31), +0.002674 in
downward-selective networks (n = 7), and +0.002613 in untuned networks
(n = 12). The difference between clusters was suggestive (eta-squared =
0.157, permutation p = 0.0176, Holm-adjusted p = 0.0528). The
variability of A across phases and the occurrence of sign changes across
phases did not differ between clusters (Holm-adjusted p = 0.684 and
0.301; Table S5A). This association is correlational.

\textbf{T4/T5 activity.} In the 50 pretrained networks, an equal-weight
projection of T4 and T5 activity onto the tangential direction had a
mean mirror-reversing component of +0.000141 (95\% CI {[}−0.000677,
+0.001055{]}, Holm-adjusted p = 1.000). Across networks its correlation
with decoded A was Spearman \(\rho\) = 0.116 (95\% CI {[}−0.193,
0.415{]}, Holm-adjusted p = 1.000), and its sign agreed with that of A
in 27 of 50 networks (Table S5B). A fixed, equally weighted readout of
T4/T5 activity thus did not reproduce the decoded response. This
concerns the tested readout only and does not show that T4/T5 activity
carries no signal related to the pattern.

\textbf{ON and OFF input currents.} A summary of the mirror-reversing
difference between ON-pathway and OFF-pathway source currents had a mean
of 4.52 × 10⁻⁸ (95\% CI {[}−1.12 × 10⁻⁷, 2.16 × 10⁻⁷{]}, Holm-adjusted p
= 1.000), a correlation with decoded A of Spearman \(\rho\) = 0.065
(95\% CI {[}−0.216, 0.341{]}, Holm-adjusted p = 1.000), and the same
sign as A in 26 of 50 networks (Table S5B). Among four secondary
measures, the mirror-reversing component of the OFF-pathway current was
negatively correlated with decoded A (Spearman \(\rho\) = −0.357,
Holm-adjusted p = 0.048 within that family); this is an exploratory,
correlational observation.

\clearpage

\Needspace{8\baselineskip}

\subsection{Supplementary figure
legends}\label{supplementary-figure-legends}

\Needspace{4\baselineskip}

\subsubsection{Supplementary Figure S1. Decoding of physical
rotation}\label{supplementary-figure-s1.-decoding-of-physical-rotation}

\begin{center}
\includegraphics[width=0.95\textwidth,height=0.76\textheight,keepaspectratio]{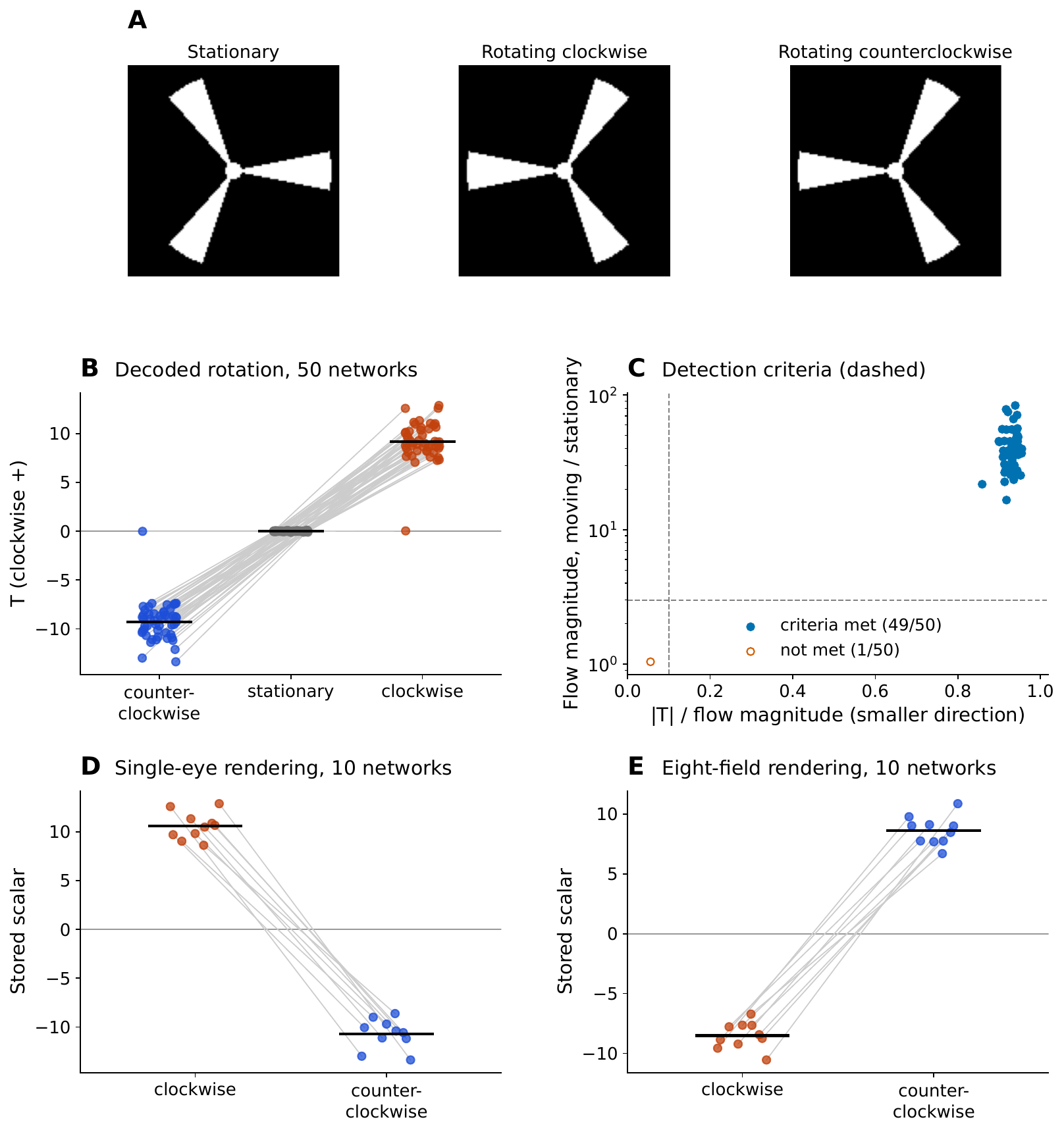}
\end{center}

\textbf{A}, The three-bladed propeller, stationary and rotating in
either direction (128 × 128 pixels, 50 frames at 50 Hz). \textbf{B},
Mean tangential flow T in the 50 pretrained networks; lines connect the
same network. The direction was correct in 50 of 50 networks.
\textbf{C}, The two criteria for detecting rotation (dashed lines); they
were met in 49 of 50 networks. \textbf{D--E}, Stored rotation scalar for
clockwise and counterclockwise rotation in networks 000--009, in the
single-eye rendering (clockwise-positive) and in the eight-field
rendering (counterclockwise-positive).

\clearpage

\clearpage

\Needspace{4\baselineskip}

\subsubsection{Supplementary Figure S2. The summation rule in two
renderings}\label{supplementary-figure-s2.-the-summation-rule-in-two-renderings}

\begin{center}
\includegraphics[width=0.95\textwidth,height=0.76\textheight,keepaspectratio]{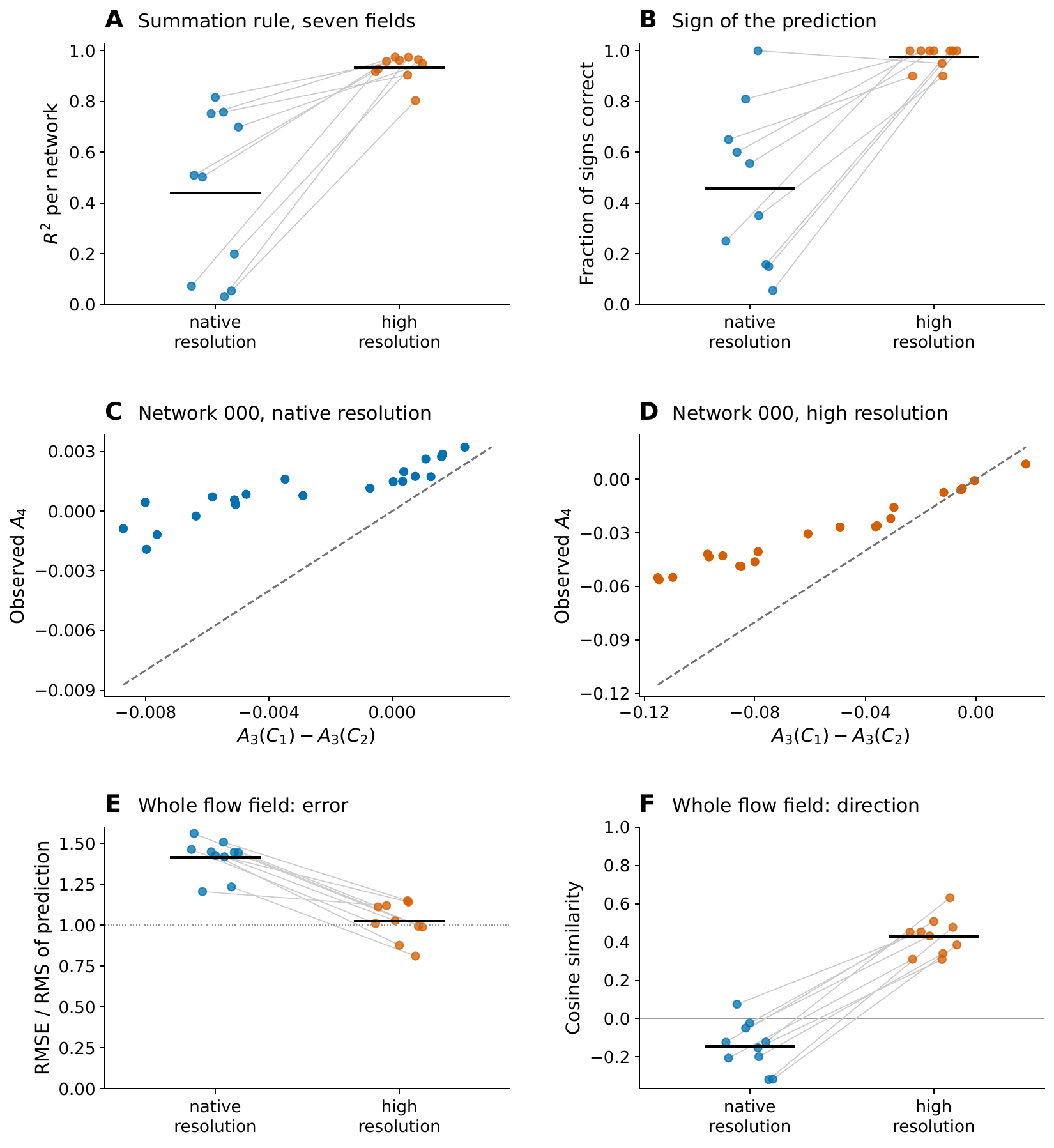}
\end{center}

Networks 000--009, seven-field layout at the native resolution and at a
higher resolution. \textbf{A}, R² of the regression of the four-level
response on the three-level difference. \textbf{B}, Fraction of pairs in
which the sign of the three-level difference matches the sign of the
four-level response. \textbf{C--D}, Four-level response against the
three-level difference for network 000 in the two renderings; dashed,
equality. \textbf{E--F}, Comparison of the whole four-level flow field
with the difference between the two three-level fields: root-mean-square
error relative to the prediction, and cosine similarity, averaged over
the 21 pairs. Lines connect the same network; bars show means.

\clearpage

\clearpage

\Needspace{4\baselineskip}

\subsubsection{Supplementary Figure S3. Prolonged static
presentation}\label{supplementary-figure-s3.-prolonged-static-presentation}

\begin{center}
\includegraphics[width=0.95\textwidth,height=0.76\textheight,keepaspectratio]{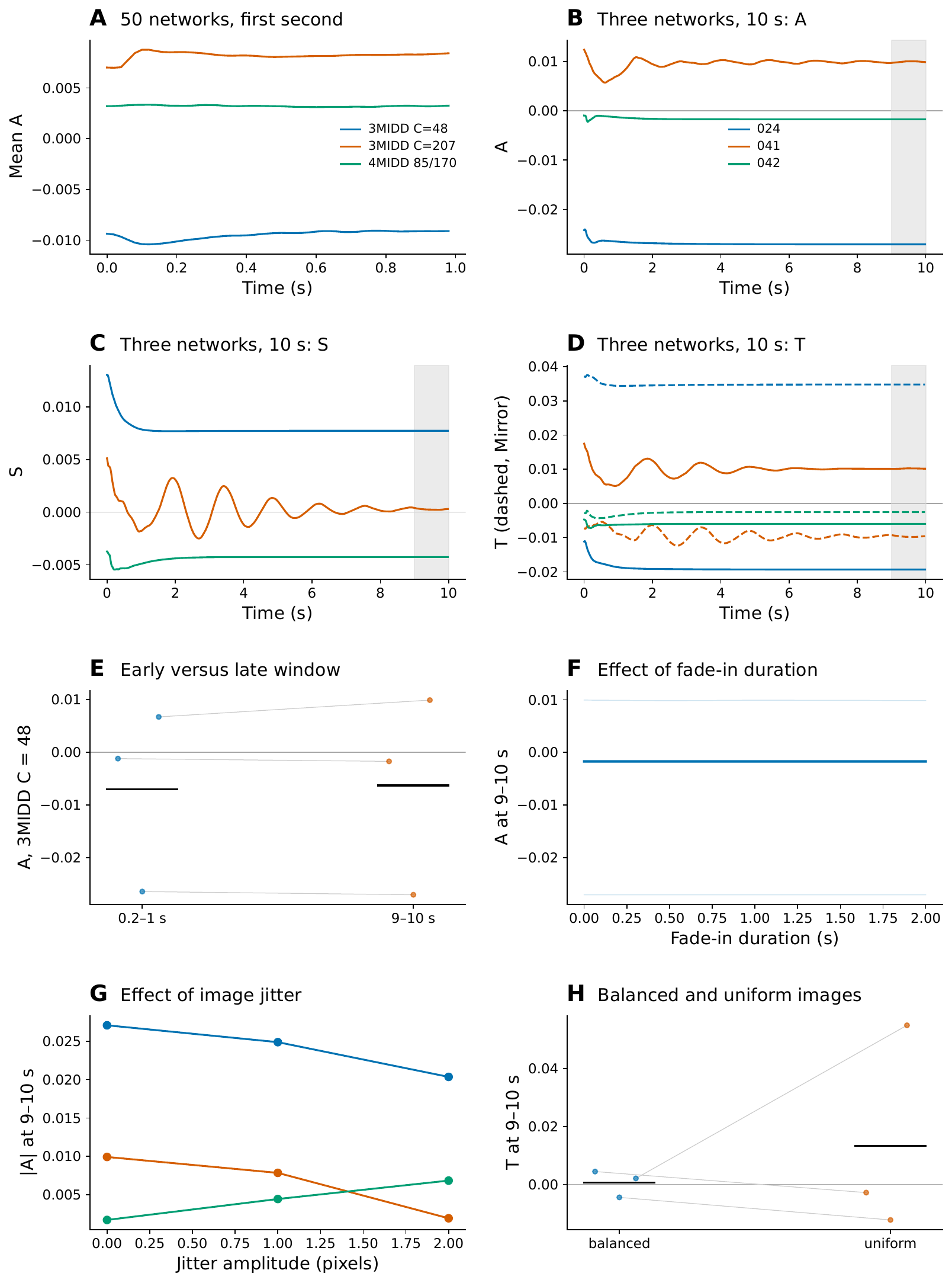}
\end{center}

\textbf{A}, Mean A in the 50 pretrained networks during the 1-s movie.
\textbf{B--D}, A, S, and T for Original (solid) and Mirror (dashed) in
three networks (024, 041, 042) during 10 s of presentation of 3MIDD C =
48; shading, the last second. \textbf{E}, A in the first and the last
second. \textbf{F}, A in the last second for four durations of the
steady-state preparation. \textbf{G}, \textbar A\textbar{} in the last
second when the image is displaced by up to 1 or 2 pixels from frame to
frame. \textbf{H}, T in the last second for the balanced pattern and the
uniform field. Values of A in the last second were −0.02707, +0.009925
and −0.001720.

\clearpage

\clearpage

\Needspace{4\baselineskip}

\subsubsection{Supplementary Figure S4. Comparison with a nonlinear
motion-detector
array}\label{supplementary-figure-s4.-comparison-with-a-nonlinear-motion-detector-array}

\begin{center}
\includegraphics[width=0.95\textwidth,height=0.76\textheight,keepaspectratio]{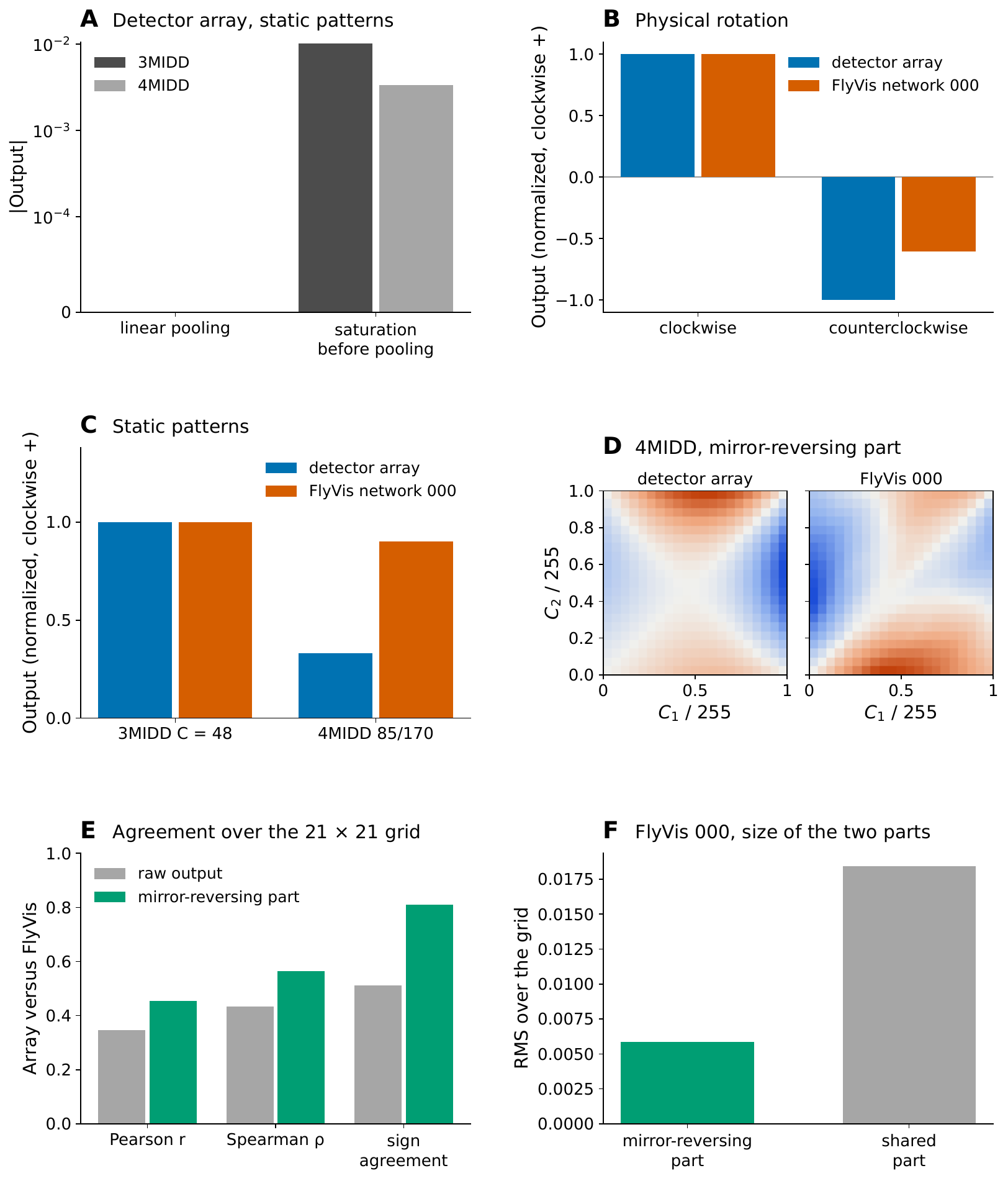}
\end{center}

Detector array after Bach and Atala-Gérard (2020) and FlyVis network 000
in the single-eye rendering. \textbf{A}, Output of the array for static
3MIDD and 4MIDD when detector outputs are summed directly and when the
saturating function is applied before summation. \textbf{B}, Output for
physical rotation, used to fix the sign of each model. \textbf{C},
Output for the static reference patterns, each normalized to its larger
value. \textbf{D}, Mirror-reversing part of the output over a 21 × 21
grid of 4MIDD luminances, normalized to its maximum. \textbf{E},
Agreement between the array and FlyVis over the grid, for the raw output
and for the mirror-reversing part; sign agreement is over the grid
points classed as robust. \textbf{F}, Root-mean-square of the
mirror-reversing and shared parts of the FlyVis output over the grid.

\clearpage

\clearpage

\Needspace{4\baselineskip}

\subsubsection{Supplementary Figure S5. Static controls, phase, and task
error}\label{supplementary-figure-s5.-static-controls-phase-and-task-error}

\begin{center}
\includegraphics[width=0.95\textwidth,height=0.76\textheight,keepaspectratio]{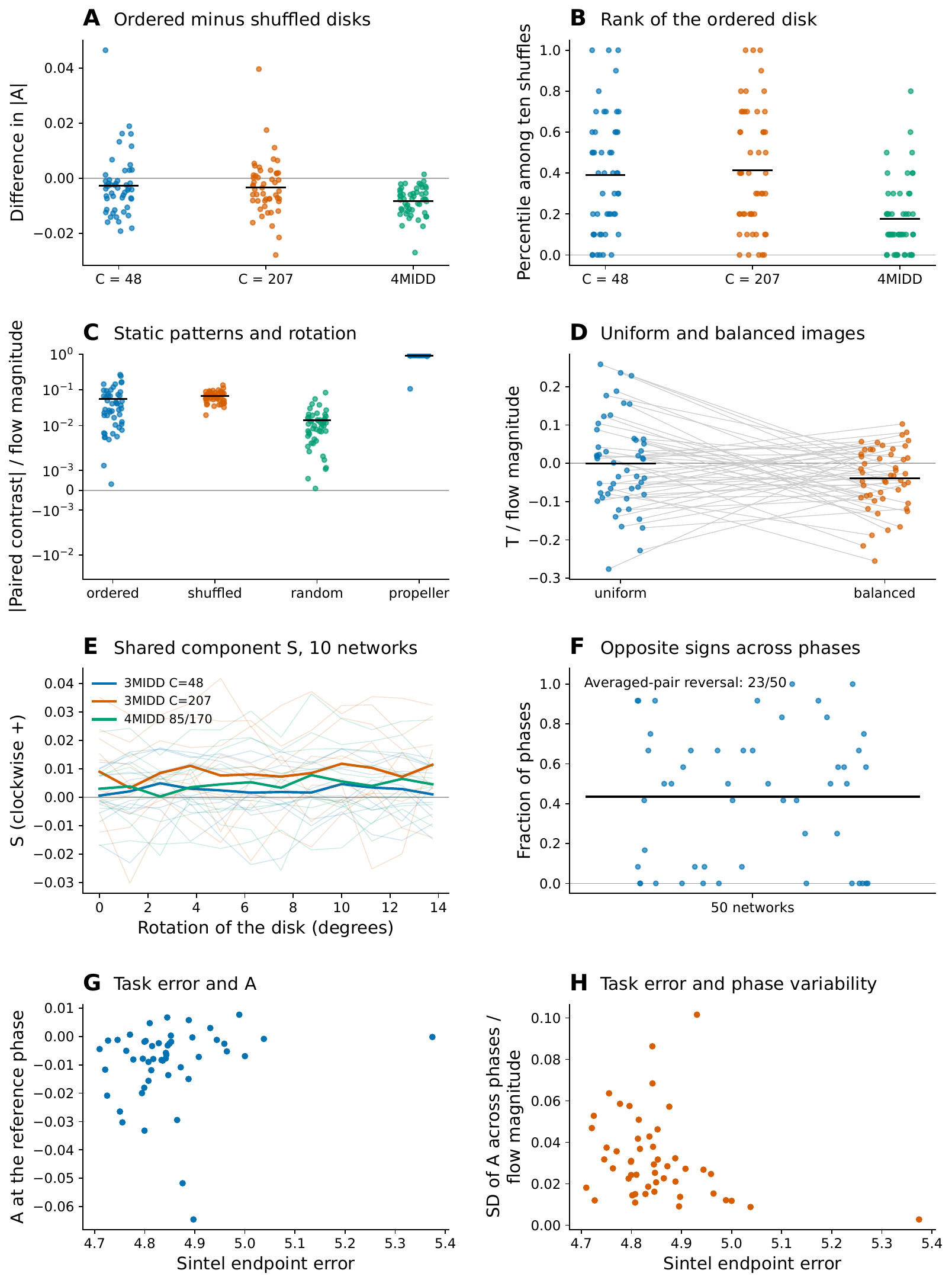}
\end{center}

Fifty pretrained networks unless stated. \textbf{A},
\textbar A\textbar{} for the ordered disk minus the mean
\textbar A\textbar{} of ten shuffled disks. \textbf{B}, Rank of the
ordered disk among the ten shuffles. \textbf{C}, Paired contrast
relative to flow magnitude for the ordered disk, shuffled disks,
random-pixel images, and the rotating propeller (3MIDD C = 48).
\textbf{D}, T relative to flow magnitude for the uniform field and the
balanced pattern. \textbf{E}, S across phase in networks 000--009.
\textbf{F}, Fraction of the twelve phases at which Original and Mirror
gave opposite signs. \textbf{G--H}, Sintel endpoint error against A at
the reference phase and against the variability of A across phases.

\clearpage

\clearpage

\Needspace{4\baselineskip}

\subsubsection{Supplementary Figure S6. Dependence on the number of
sectors}\label{supplementary-figure-s6.-dependence-on-the-number-of-sectors}

\begin{center}
\includegraphics[width=0.95\textwidth,height=0.76\textheight,keepaspectratio]{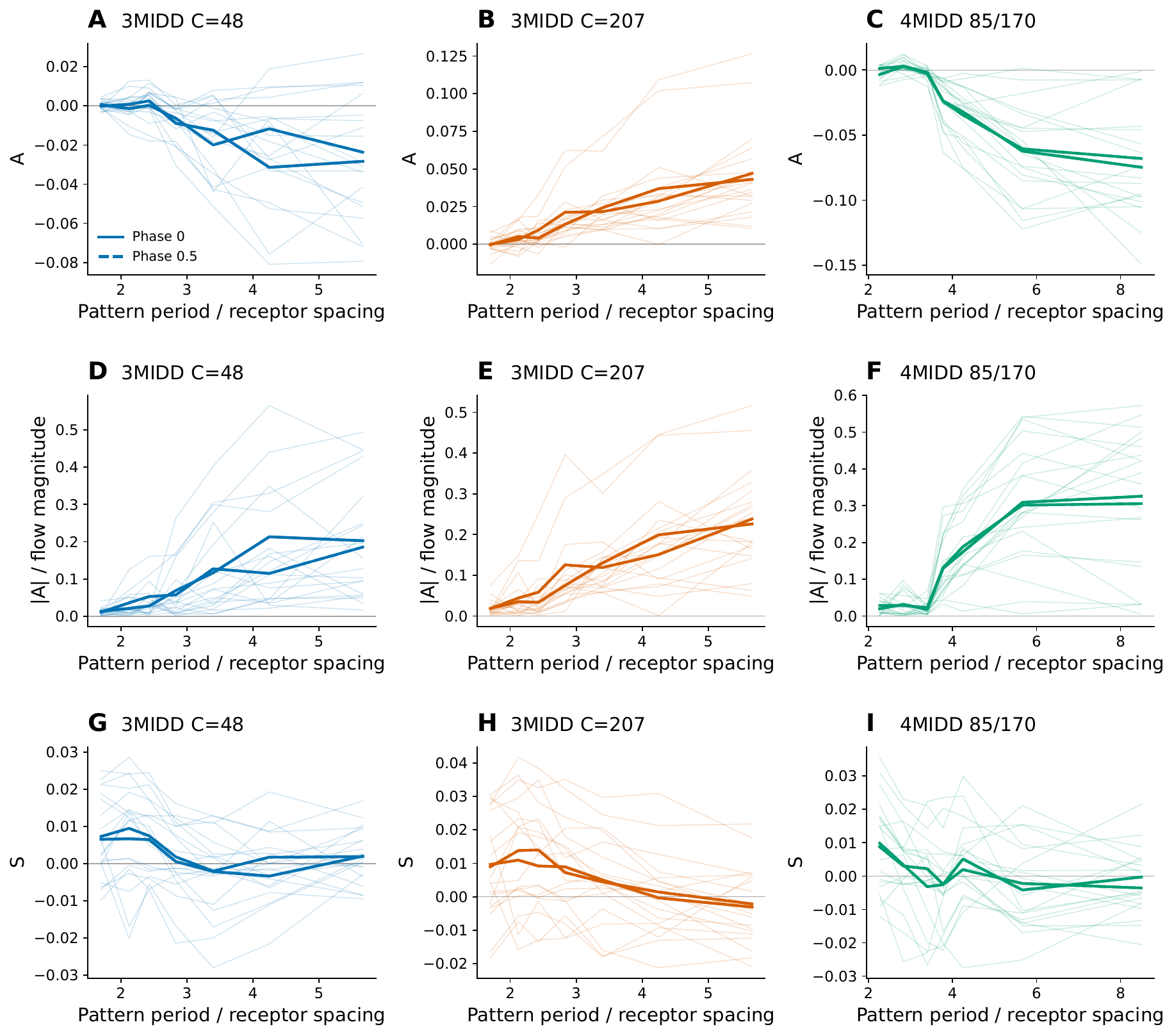}
\end{center}

Ten pretrained networks; 3MIDD with 36--120 sectors and 4MIDD with
32--120 sectors, at two phases. Columns, the three reference luminance
settings; rows, A, \textbar A\textbar{} relative to flow magnitude, and
S. The horizontal axis is the arc length of one pattern period divided
by the receptor spacing. Thin lines, individual networks; thick lines,
means for the two phases.

\clearpage

\clearpage

\Needspace{4\baselineskip}

\subsubsection{Supplementary Figure S7. Held-out prediction and
comparison
predictors}\label{supplementary-figure-s7.-held-out-prediction-and-comparison-predictors}

\begin{center}
\includegraphics[width=0.95\textwidth,height=0.76\textheight,keepaspectratio]{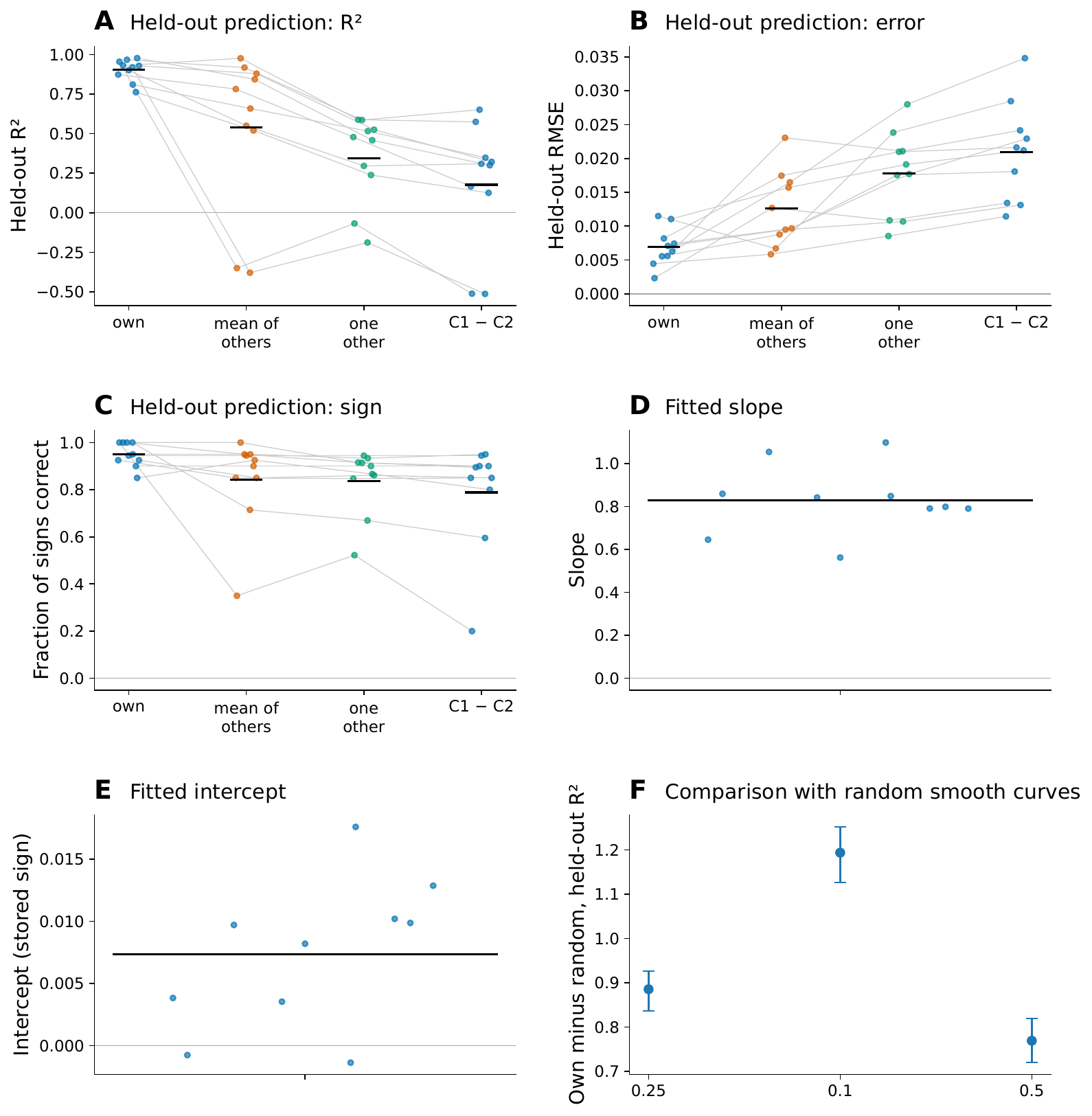}
\end{center}

Networks 000--009, eight-field rendering; values in the stored,
counterclockwise-positive sign. \textbf{A--C}, Held-out R²,
root-mean-square error, and fraction of correct signs when the
three-level responses are those of the same network, the mean of the
other networks, one other network, or are replaced by the luminance
difference. \textbf{D--E}, Slope and intercept of the fit in each
network. \textbf{F}, Difference in held-out R² between the network's own
three-level responses and random smooth functions, for three length
scales; intervals from bootstrap resampling of networks.

\clearpage

\clearpage

\Needspace{4\baselineskip}

\subsubsection{Supplementary Figure S8. Development of responses during
training}\label{supplementary-figure-s8.-development-of-responses-during-training}

\begin{center}
\includegraphics[width=0.95\textwidth,height=0.76\textheight,keepaspectratio]{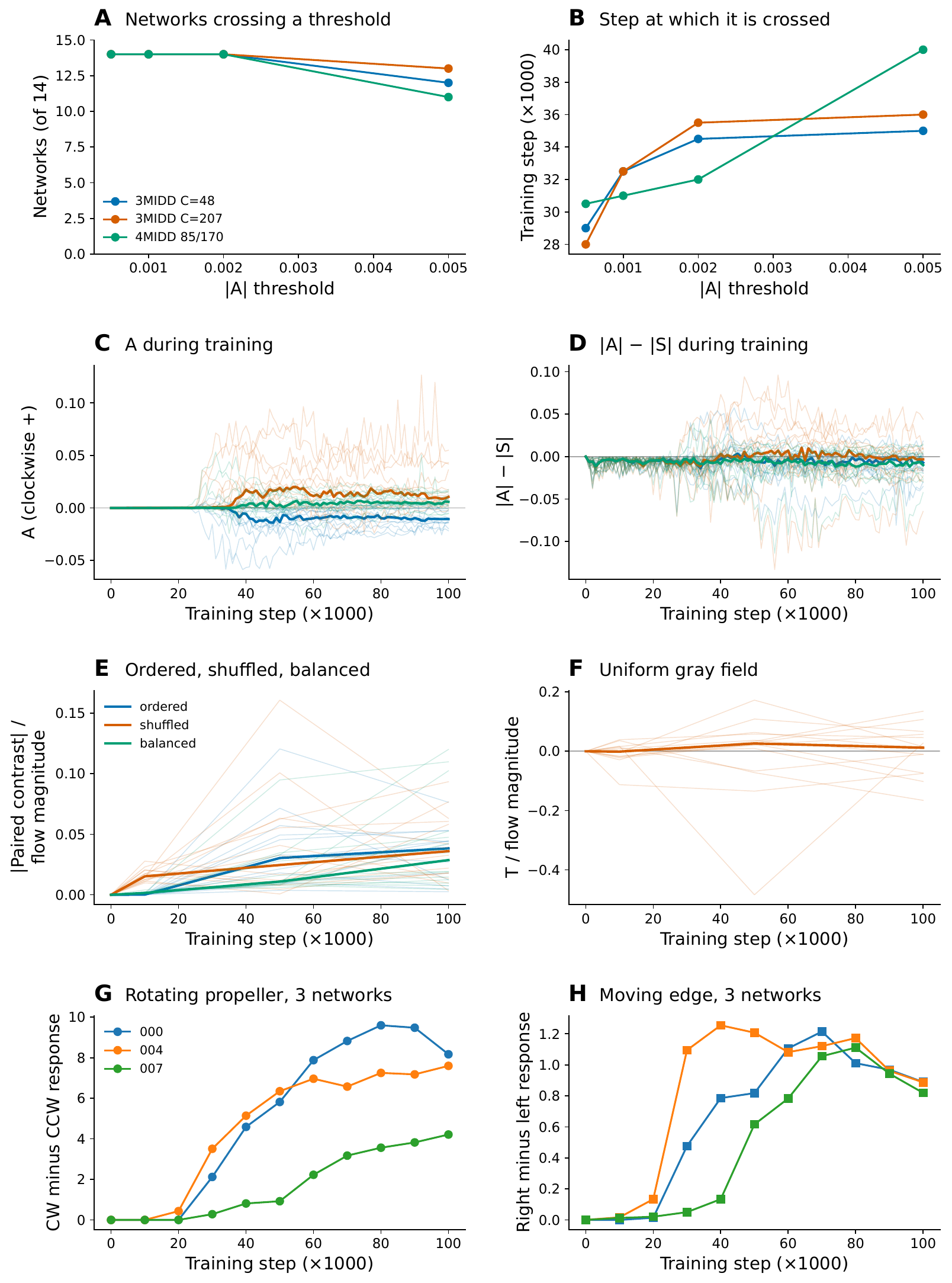}
\end{center}

Fourteen networks trained from scratch. \textbf{A--B}, Number of
networks in which \textbar A\textbar{} exceeds a threshold by step
100,000, and the median step at which it does so for three consecutive
checkpoints. \textbf{C--D}, A and \textbar A\textbar{} −
\textbar S\textbar{} during training; thin lines, individual networks;
thick lines, medians. \textbf{E}, Paired contrast relative to flow
magnitude for the ordered, shuffled and balanced 3MIDD C = 48 at four
steps. \textbf{F}, T relative to flow magnitude for the uniform field.
\textbf{G--H}, Response to the rotating propeller and to moving edges in
three networks.

\clearpage

\clearpage

\Needspace{4\baselineskip}

\subsubsection{Supplementary Figure S9. Controls for the interventions,
and activity of T4
subtypes}\label{supplementary-figure-s9.-controls-for-the-interventions-and-activity-of-t4-subtypes}

\begin{center}
\includegraphics[width=0.95\textwidth,height=0.76\textheight,keepaspectratio]{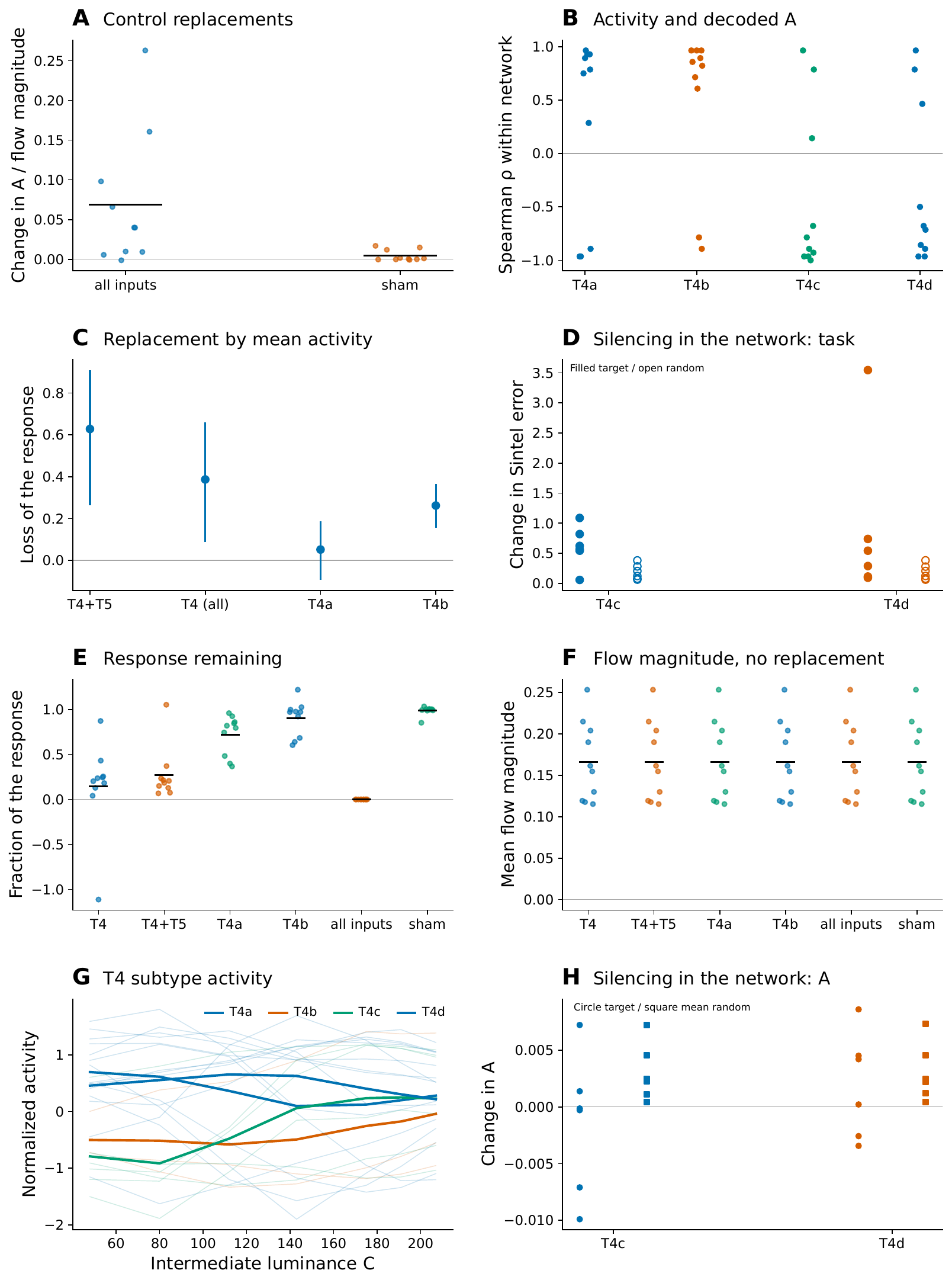}
\end{center}

\textbf{A}, Change in A when all decoder inputs, or Tm1 alone, are
replaced by their activity for a uniform gray field (networks 000--009).
\textbf{B}, Spearman correlation, within networks and across seven
luminances, between the activity measure of each T4 subtype and decoded
A. \textbf{C}, Loss of the response when activity is replaced by its
mean over the 21 three-level conditions; means and 95\% bootstrap
intervals. \textbf{D}, Change in Sintel endpoint error when T4c or T4d
is silenced in the recurrent network (filled) or when the same number of
randomly chosen T4 cells is silenced (open); six networks trained from
scratch. \textbf{E}, Fraction of the response that remains after each
replacement. \textbf{F}, Mean flow magnitude without replacement.
\textbf{G}, Activity measure of the T4 subtypes against luminance; thin
lines, individual networks. \textbf{H}, Change in phase-averaged A for
the silencing in D (circles, target; squares, mean of random sets).

\clearpage

\clearpage

\Needspace{4\baselineskip}

\subsubsection{Supplementary Figure S10. Exchange of decoders between
networks}\label{supplementary-figure-s10.-exchange-of-decoders-between-networks}

\begin{center}
\includegraphics[width=0.95\textwidth,height=0.76\textheight,keepaspectratio]{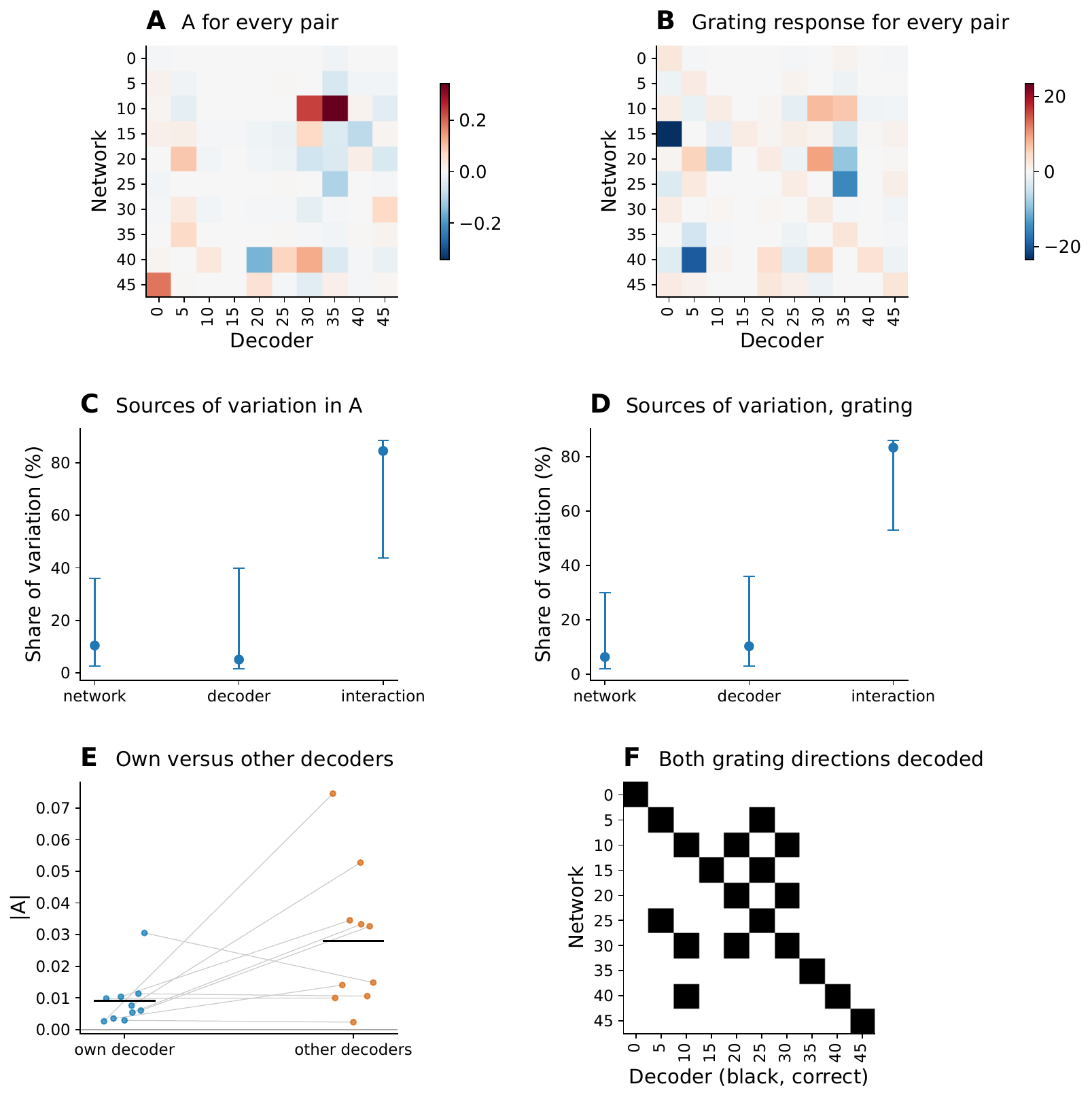}
\end{center}

Ten pretrained networks (000, 005, \ldots, 045), each read out by each
of the ten decoders. \textbf{A}, A for 3MIDD C = 48 for every pair.
\textbf{B}, Response to a drifting grating for every pair.
\textbf{C--D}, Share of the variation in A and in the grating response
attributable to network, decoder, and their interaction, with 95\%
intervals from 10,000 bootstrap resamples of model identities.
\textbf{E}, \textbar A\textbar{} with a network's own decoder and
averaged over the other nine. \textbf{F}, Pairs in which both directions
of the grating were decoded with the correct sign.

\clearpage

\Needspace{8\baselineskip}

\subsection{References}\label{references}

\protect\phantomsection\label{refs}

\clearpage

\Needspace{8\baselineskip}

\subsection{Supplementary tables}\label{supplementary-tables}

\begingroup
\small

\Needspace{4\baselineskip}

\subsubsection{Table S1. Networks and conditions of each
analysis}\label{table-s1.-networks-and-conditions-of-each-analysis}

Flow is clockwise-positive except for the stored eight-field scalars,
which are counterclockwise-positive. All measures use frames 10--49 of a
50-frame movie.

\begin{longtable}[]{@{}
  >{\raggedright\arraybackslash}p{(\linewidth - 8\tabcolsep) * \real{0.2000}}
  >{\raggedright\arraybackslash}p{(\linewidth - 8\tabcolsep) * \real{0.2100}}
  >{\raggedright\arraybackslash}p{(\linewidth - 8\tabcolsep) * \real{0.1700}}
  >{\raggedright\arraybackslash}p{(\linewidth - 8\tabcolsep) * \real{0.2000}}
  >{\raggedright\arraybackslash}p{(\linewidth - 8\tabcolsep) * \real{0.2200}}@{}}
\toprule\noalign{}
\begin{minipage}[b]{\linewidth}\raggedright
Analysis
\end{minipage} & \begin{minipage}[b]{\linewidth}\raggedright
Figures
\end{minipage} & \begin{minipage}[b]{\linewidth}\raggedright
Networks
\end{minipage} & \begin{minipage}[b]{\linewidth}\raggedright
Rendering
\end{minipage} & \begin{minipage}[b]{\linewidth}\raggedright
Conditions
\end{minipage} \\
\midrule\noalign{}
\endhead
\bottomrule\noalign{}
\endlastfoot
Reference patterns and luminance series & 1, 3 & 50 pretrained & single
eye & three reference patterns; 15 luminances \\
Static controls & 3E--F, S5 & 50 pretrained & single eye & ten shuffles
per pattern; balanced, random-pixel and uniform images \\
Training & 2, S8 & 14 trained from scratch & single eye & every 1,000
steps to step 100,000 \\
Summation rule & 4, S7 & 000--009 & eight fields & seven luminances, 21
pairs \\
Comparison of renderings & S2 & 000--009 & seven fields, two resolutions
& seven luminances, 21 pairs \\
Phase & 5A--B, S5E--F & 50 pretrained (C = 48); 000--009 (other
patterns) & single eye & 12 phases over one 15° period \\
Placement and radial sampling & 5C--E & 000--009 & single eye & shifts
of 3 pixels; seven radial bins \\
Number of sectors & S6 & 008, 009, 005, 000--004, 006, 007 & single eye
& seven sector counts, two phases \\
Task error & S5G--H & 50 pretrained & single eye & 15 Sintel samples \\
T4c tuning & 5F & 50 pretrained & single eye & 3MIDD C = 48, phase
average \\
Replacement at the decoder input & 6B--C, S9A, E, F & 000--009 & single
eye & replacement by activity for a uniform gray field \\
Replacement by mean activity & S9C & 000--009 & native and high
resolution & mean over 21 three-level conditions \\
Activity of T4 subtypes & S9B, G & 000--009 & eight fields & seven
luminances \\
Silencing in the recurrent network & S9D, H & six trained from scratch,
step 250,000 & single eye & 12 phases; 199 random sets \\
Exchange of decoders & 6D--E, S10 & 000, 005, \ldots, 045 & single eye &
10 × 10 network--decoder pairs \\
Prolonged presentation & S3 & 024, 041, 042 & single eye & 500 frames \\
Propeller & 1B, S1 & 50 pretrained; 000--009 for eight fields & single
eye; eight fields & stationary, clockwise, counterclockwise \\
Detector array & S4 & 000 & single eye & 21 × 21 grid of 4MIDD
luminances \\
\end{longtable}

\clearpage

\Needspace{4\baselineskip}

\subsubsection{Table S2. Files holding the network-level
estimates}\label{table-s2.-files-holding-the-network-level-estimates}

Estimates for individual networks, with intervals, are collected in
\texttt{\seqsplit{figures/supplementary/tables/TableS2\_model\_unit\_estimates.csv}}.
The table lists the files from which they were taken and the number of
entries from each.

\begin{longtable}[]{@{}ll@{}}
\toprule\noalign{}
Source file & Entries \\
\midrule\noalign{}
\endhead
\bottomrule\noalign{}
\endlastfoot
matched\_control\_bootstrap\_summary.csv & 15 \\
official50\_shuffle\_summary.csv & 15 \\
comparator\_contrasts.csv & 3 \\
comparator\_summary.csv & 16 \\
composition\_bootstrap\_summary.csv & 8 \\
geometry\_bootstrap.csv & 120 \\
official50\_phase\_reliability.csv & 1 \\
phase\_bootstrap.csv & 24 \\
learning\_bootstrap\_summary.csv & 15 \\
learning\_stability\_sign\_tendency\_100k.csv & 3 \\
official50\_performance\_primary\_relations.csv & 3 \\
denominator\_audit.csv & 18 \\
replacement\_bootstrap.csv & 32 \\
robust\_intervention\_summary.csv & 90 \\
duration\_bootstrap.csv & 90 \\
sector\_bootstrap.csv & 30 \\
\end{longtable}

\clearpage

\Needspace{4\baselineskip}

\subsubsection{Table S3. Exchange of decoders: sources of
variation}\label{table-s3.-exchange-of-decoders-sources-of-variation}

Share of the variation over the 10 × 10 table of network--decoder pairs
(frames 10--49). Each pair is measured once, so interaction includes
measurement error. All windows and measures are in
\texttt{\seqsplit{figures/supplementary/tables/TableS3\_crossswap\_SS.csv}}.

\begin{longtable}[]{@{}llll@{}}
\toprule\noalign{}
Response & Source & Share (\%) & 95\% interval (\%) \\
\midrule\noalign{}
\endhead
\bottomrule\noalign{}
\endlastfoot
A, 3MIDD C = 48 & network & 10 & 3--36 \\
A, 3MIDD C = 48 & decoder & 5 & 2--40 \\
A, 3MIDD C = 48 & interaction & 84 & 44--88 \\
Drifting grating & network & 6 & 2--30 \\
Drifting grating & decoder & 10 & 3--36 \\
Drifting grating & interaction & 83 & 53--86 \\
\end{longtable}

\clearpage

\Needspace{4\baselineskip}

\subsubsection{Table S4. Files needed to reproduce the
figures}\label{table-s4.-files-needed-to-reproduce-the-figures}

Paths, SHA-256 checksums and the script that produces each figure are
listed in
\texttt{\seqsplit{figures/supplementary/tables/TableS4\_reproduction\_inventory.csv}}
(115 entries).

\clearpage

\Needspace{4\baselineskip}

\subsubsection{Table S5A. Response to 3MIDD C = 48 by T4c
tuning}\label{table-s5a.-response-to-3midd-c-48-by-t4c-tuning}

Fifty pretrained networks. Entries are means or proportions with 95\%
bootstrap intervals; p values are from permutation tests, unadjusted and
Holm-adjusted.

\begin{longtable}[]{@{}
  >{\raggedright\arraybackslash}p{(\linewidth - 8\tabcolsep) * \real{0.2000}}
  >{\raggedright\arraybackslash}p{(\linewidth - 8\tabcolsep) * \real{0.2100}}
  >{\raggedright\arraybackslash}p{(\linewidth - 8\tabcolsep) * \real{0.1700}}
  >{\raggedright\arraybackslash}p{(\linewidth - 8\tabcolsep) * \real{0.2000}}
  >{\raggedright\arraybackslash}p{(\linewidth - 8\tabcolsep) * \real{0.2200}}@{}}
\toprule\noalign{}
\begin{minipage}[b]{\linewidth}\raggedright
Measure
\end{minipage} & \begin{minipage}[b]{\linewidth}\raggedright
Upward (n = 31)
\end{minipage} & \begin{minipage}[b]{\linewidth}\raggedright
Downward (n = 7)
\end{minipage} & \begin{minipage}[b]{\linewidth}\raggedright
Untuned (n = 12)
\end{minipage} & \begin{minipage}[b]{\linewidth}\raggedright
Effect size; p (raw / Holm)
\end{minipage} \\
\midrule\noalign{}
\endhead
\bottomrule\noalign{}
\endlastfoot
A averaged over phases & -0.00771 {[}-0.013, -0.0032{]} & 0.00267
{[}-0.00134, 0.00666{]} & 0.00261 {[}-0.00181, 0.00713{]} &
eta-squared=0.157; 0.0176 / 0.0528 \\
SD of A across phases / flow magnitude & 0.0323 {[}0.0268, 0.0382{]} &
0.0368 {[}0.0203, 0.0563{]} & 0.0283 {[}0.0166, 0.0443{]} &
eta-squared=0.0164; 0.684 / 0.684 \\
Fraction of networks changing sign across phases & 0.613 {[}0.452,
0.774{]} & 1 {[}1, 1{]} & 0.667 {[}0.417, 0.917{]} & Cramér V=0.281;
0.151 / 0.301 \\
\end{longtable}

\clearpage

\Needspace{4\baselineskip}

\subsubsection{Table S5B. T4/T5 activity and ON/OFF
currents}\label{table-s5b.-t4t5-activity-and-onoff-currents}

Fifty pretrained networks, 3MIDD C = 48, twelve phases averaged within
network. p values are Holm-adjusted within the primary or the secondary
family of tests.

\begin{longtable}[]{@{}
  >{\raggedright\arraybackslash}p{(\linewidth - 10\tabcolsep) * \real{0.2500}}
  >{\raggedright\arraybackslash}p{(\linewidth - 10\tabcolsep) * \real{0.1900}}
  >{\raggedright\arraybackslash}p{(\linewidth - 10\tabcolsep) * \real{0.1400}}
  >{\raggedright\arraybackslash}p{(\linewidth - 10\tabcolsep) * \real{0.1400}}
  >{\raggedright\arraybackslash}p{(\linewidth - 10\tabcolsep) * \real{0.1400}}
  >{\raggedright\arraybackslash}p{(\linewidth - 10\tabcolsep) * \real{0.1400}}@{}}
\toprule\noalign{}
\begin{minipage}[b]{\linewidth}\raggedright
Measure
\end{minipage} & \begin{minipage}[b]{\linewidth}\raggedright
Estimate
\end{minipage} & \begin{minipage}[b]{\linewidth}\raggedright
95\% interval
\end{minipage} & \begin{minipage}[b]{\linewidth}\raggedright
p
\end{minipage} & \begin{minipage}[b]{\linewidth}\raggedright
Adjusted p
\end{minipage} & \begin{minipage}[b]{\linewidth}\raggedright
Family
\end{minipage} \\
\midrule\noalign{}
\endhead
\bottomrule\noalign{}
\endlastfoot
T4/T5 activity: mean mirror-reversing component & +0.000141 &
{[}-0.000677, +0.001055{]} & 0.755 & 1 & primary \\
T4/T5 activity: correlation with decoded A & rho=+0.116 & {[}-0.193,
+0.415{]} & 0.417 & 1 & primary \\
T4/T5 activity: same sign as decoded A & 27/50 (54\%) & {[}39.3\%,
68.2\%{]} & 0.672 & 1 & primary \\
ON minus OFF current: mean mirror-reversing component & 4.52e-08 &
{[}-1.12e-07, 2.16e-07{]} & 0.606 & 1 & primary \\
ON minus OFF current: correlation with decoded A & rho=+0.065 &
{[}-0.216, +0.341{]} & 0.653 & 1 & primary \\
ON minus OFF current: same sign as decoded A & 26/50 (52\%) & {[}37.4\%,
66.3\%{]} & --- & --- & primary \\
OFF current: correlation with decoded A & rho=-0.357 & {[}-0.606,
-0.051{]} & 0.0119 & 0.0476 & secondary \\
\end{longtable}

\clearpage

\Needspace{4\baselineskip}

\subsubsection{Table S6. Selected results and the files that hold
them}\label{table-s6.-selected-results-and-the-files-that-hold-them}

Binomial tests are two-sided and exact; the Bonferroni adjustment is
across the three patterns. The values are read from these files under
\texttt{\seqsplit{data/precomputed/}}:

\begin{itemize}
\tightlist
\item
  \texttt{\seqsplit{fig04/official50\_phase\_reliability.csv}}
\item
  \texttt{\seqsplit{fig03/composition\_bootstrap\_summary.csv}}
\item
  \texttt{\seqsplit{fig06/crossswap\_direction\_accuracy.csv}}
\item
  \texttt{\seqsplit{fig05/learning\_stability\_sign\_tendency\_100k.csv}}
\end{itemize}

\begin{longtable}[]{@{}
  >{\raggedright\arraybackslash}p{(\linewidth - 4\tabcolsep) * \real{0.6000}}
  >{\raggedright\arraybackslash}p{(\linewidth - 4\tabcolsep) * \real{0.1700}}
  >{\raggedright\arraybackslash}p{(\linewidth - 4\tabcolsep) * \real{0.2300}}@{}}
\toprule\noalign{}
\begin{minipage}[b]{\linewidth}\raggedright
Result
\end{minipage} & \begin{minipage}[b]{\linewidth}\raggedright
Figure
\end{minipage} & \begin{minipage}[b]{\linewidth}\raggedright
Value
\end{minipage} \\
\midrule\noalign{}
\endhead
\bottomrule\noalign{}
\endlastfoot
ICC(A,1) of A across phases & Fig. 5B & 0.765 (95\% interval
0.596--0.868) \\
Networks changing sign across phases & Fig. 5A & 34/50 \\
Held-out R² of the summation rule & Fig. 4D & 0.902 (95\% interval
0.859--0.940) \\
Both grating directions decoded: own / other decoders & Fig. 6E & 10/10;
9/90 \\
Sign of A after training, 3MIDD C = 48 & Fig. 2D & 12/14 negative; p =
0.0129 (Bonferroni 0.0388) \\
Sign of A after training, 3MIDD C = 207 & Fig. 2D & 13/14 positive; p =
0.00183 (Bonferroni 0.00549) \\
Sign of A after training, 4MIDD 85/170 & Fig. 2D & 11/14 positive; p =
0.0574 (Bonferroni 0.172) \\
\end{longtable}

\endgroup

\end{document}